\pdfoutput=1
\documentclass[11pt]{article}

\usepackage[margin=1in,headheight=14pt,headsep=18pt]{geometry}
\usepackage[T1]{fontenc}
\usepackage[utf8]{inputenc}
\usepackage{lmodern}
\usepackage{microtype}
\usepackage{amsmath,amssymb,amsthm,mathtools}
\usepackage{enumitem}
\usepackage{booktabs}
\usepackage{array}
\usepackage{xcolor}
\usepackage{tikz}
\usetikzlibrary{arrows.meta,positioning,shapes.geometric,fit,calc,patterns,decorations.pathreplacing}
\usepackage[colorlinks=true,linkcolor=blue!55!black,citecolor=green!40!black,urlcolor=blue!55!black]{hyperref}
\usepackage{fancyhdr}
\usepackage[capitalize,nameinlink,noabbrev]{cleveref}
\crefname{appendix}{Appendix}{Appendices}
\Crefname{appendix}{Appendix}{Appendices}

\definecolor{accentblue}{RGB}{32,84,147}
\definecolor{softblue}{RGB}{232,241,250}
\definecolor{accentteal}{RGB}{15,118,110}
\definecolor{softteal}{RGB}{229,245,242}
\definecolor{accentamber}{RGB}{180,83,9}
\definecolor{softamber}{RGB}{254,243,199}
\definecolor{accentred}{RGB}{153,27,27}
\definecolor{softred}{RGB}{254,226,226}
\definecolor{accentpurple}{RGB}{107,33,168}
\definecolor{softpurple}{RGB}{243,232,255}
\definecolor{neutralgray}{RGB}{100,116,139}
\definecolor{softgray}{RGB}{241,245,249}

\newtheorem{theorem}{Theorem}[section]
\newtheorem{lemma}[theorem]{Lemma}
\newtheorem{proposition}[theorem]{Proposition}
\newtheorem{corollary}[theorem]{Corollary}
\newtheorem{claim}[theorem]{Claim}
\newtheorem{observation}[theorem]{Observation}
\newtheorem{fact}[theorem]{Fact}
\crefname{claim}{Claim}{Claims}
\crefname{observation}{Observation}{Observations}
\crefname{fact}{Fact}{Facts}
\theoremstyle{definition}
\newtheorem{definition}[theorem]{Definition}
\theoremstyle{remark}

\newenvironment{claimproof}[1][Proof of the claim]{%
  \begin{proof}[#1]%
}{%
  \end{proof}%
}

\newcommand{\paperbox}[4]{%
  \par\smallskip\noindent
  \begin{tikzpicture}
    \node[
      draw=#1, line width=0.6pt, fill=#2,
      rounded corners=2.5pt,
      inner xsep=10pt, inner ysep=6pt,
      text width=\dimexpr\linewidth-22pt\relax,
      align=left
    ] (box) {%
      {\small\textbf{\color{#1}#3}}\par\vspace{2pt}
      {\small #4}%
    };
    \fill[#1]
      ([xshift=0.3pt,yshift=-0.3pt]box.north west)
      -- ([xshift=3.2pt,yshift=-0.3pt]box.north west)
      -- ([xshift=3.2pt,yshift=0.3pt]box.south west)
      -- ([xshift=0.3pt,yshift=0.3pt]box.south west) -- cycle;
  \end{tikzpicture}%
  \par\smallskip
}

\fancypagestyle{plain}{%
  \fancyhf{}%
}

\newcommand{\W}{\mathcal{W}}                 %
\newcommand{\Sch}{\mathcal{S}}               %
\newcommand{\Pl}{\mathcal{P}}                %
\newcommand{\D}{\mathcal{D}}                 %
\newcommand{\dist}{\operatorname{dist}}
\newcommand{\agree}{\operatorname{agree}}
\newcommand{\cost}{\operatorname{cost}}
\newcommand{\Lookup}{\mathrm{Lookup}}
\newcommand{\Insert}{\mathrm{Insert}}
\newcommand{\Delete}{\mathrm{Delete}}

\newcommand{\eps}{\varepsilon}
\newcommand{\Nhat}{\widehat{N}}             %
\newcommand{\tins}{t_{\mathrm{ins}}}
\newcommand{\tlook}{t_{\mathrm{look}}}
\newcommand{\mins}{m_{\mathrm{ins}}}
\newcommand{\mlook}{m_{\mathrm{look}}}

\allowdisplaybreaks
\title{Constant-Time Dynamic Dictionaries Need Randomness}
\author{%
  Sorrachai Yingchareonthawornchai\thanks{Supported by Dr.~Max R\"ossler, the Walter Haefner Foundation, and the ETH Z\"urich Foundation.}\\[-2pt]
  {\small Institute for Theoretical Studies, ETH Zurich}%
  \and
  Goran Zuzic\\[-2pt]
  {\small Google Research}%
}
\date{}%

\begin{document}
\maketitle
\thispagestyle{plain}

\begin{abstract}
Can we derandomize hash tables? For a fixed set of keys, such a deterministic structure exists, by a classical theorem of Fredman, Koml\'os and Szemer\'edi. Whether one exists for a dynamic dictionary is the first problem on Thorup's list of open problems in memory of P\u{a}tra\c{s}cu; they regarded it as the most important derandomization problem left in theoretical computer science apart from $\mathrm{RP} = \mathrm{P}$.

We prove that no deterministic data structure maintains a set of $N$ keys from a universe of size $N^2$ in $O(N)$ words of memory with constant time per insertion and lookup, not even amortized. In fact, we prove a stronger bound in the cell-probe model. Starting from the empty set, there exists a sequence of $O(N)$ insertions and lookups that takes $\Omega(N\log\log\log N)$ time.
The bound follows from a trade-off: if lookups take constant time, then insertions take polynomial time.
Lower bounds of this kind were known for restricted classes of hashing schemes.
We also completely classify the key lengths for which constant time is possible: keys of at most $\log N + O(\log\log N)$ bits and keys of $N^{\Omega(1)}$ bits, and no others.
The proof uses an adversary that looks at the contents of the memory before it chooses the next operation.
All main results have been formally verified in Lean.
\end{abstract}

\section{Introduction}
\label{sec:intro}

Hash tables maintain a set of keys under insertions, deletions and lookups in constant time per operation and with memory proportional to the number of keys~\cite{DKM94,ANS10}.
They rely on random hash functions, and their guarantees hold in expectation or with high probability.
We prove that the randomness is necessary: for a set of $N$ keys from a universe of size $N^2$, no deterministic data structure with $O(N)$ words of memory supports insertions and lookups in constant time, not even amortized.

For a set that does not change, randomness is not needed.
Fredman, Koml\'os and Szemer\'edi~\cite{FKS84} showed that every set of $N$ keys can be stored in $O(N)$ words so that a lookup takes constant time in the worst case, and the table can be built deterministically in $O(N\log N)$ time~\cite{HMP01}.
For a set that changes, no deterministic structure with constant time and linear space is known that works for all key lengths.
Whether one exists is an old question~\cite{Sun91}.
It is the first problem on Thorup's list of open problems in memory of Mihai P\u{a}tra\c{s}cu~\cite{Tho13}:

\paperbox{accentblue}{softblue!60}{Problem 1 of~\cite{Tho13}: deterministic dictionaries}{%
``Does there exist a perfect deterministic dictionary using linear space while supporting both lookups and updates in worst-case constant time?''}

\noindent
Thorup adds: ``Apart from RP=P, we thought of this as the most important derandomization problem left in theoretical computer science.''
A positive answer, he writes, would be a major breakthrough even with amortization.
He continues: ``We believe that the true answer is negative, but how can we prove it?''

Our result answers the question in the negative, even with amortization.
The proof works in the cell-probe model, so it applies to every algorithm on a random-access machine.
Lower bounds for dictionaries were known before only for restricted classes of algorithms.

\subsection{Results}
\label{sec:results}

\paragraph{The model.}
We use the cell-probe model of Yao~\cite{Yao81}.
The memory consists of $S$ cells, and each cell holds a word of $w$ bits.
A key is a word, and the set contains at most $N$ keys.
Space is linear: $S = O(N)$.
An operation reads and writes cells, and its cost is the number of times it reads or writes a cell.
All computation is free.
A lower bound in this model therefore holds for every program on a random-access machine with word length $w$, whatever its instruction set.
The data structure is deterministic: which cells an operation touches depends only on the operation and on the contents of the memory.
We ask only for \emph{membership}: a lookup reports whether its key is in the set.

\begin{theorem}[no constant time]
\label{thm:main}
Let $w = 2\lceil\log_2 N\rceil$, so that keys come from a universe of size about $N^2$.
Every deterministic membership structure with $O(N)$ cells has a sequence of at most $2N$ insertions and lookups, starting from the empty set, on which it makes $\Omega(N \log\log\log N)$ cell probes.
\end{theorem}

That is, the amortized cost is $\Omega(\log\log\log N)$ probes per operation.
A hash table performs every sequence of $2N$ operations with $O(N)$ probes in expectation.
\Cref{thm:main} therefore separates deterministic from randomized data structures for one of the most basic problems.
The model is the standard one.
In particular, the theorem does not restrict how the structure organizes its memory, unlike earlier lower bounds, which applied to restricted classes of algorithms (\cref{sec:related}).

The bound is small, however: the best deterministic structure known for these parameters takes $O\bigl((\log\log N)^2/\log\log\log N\bigr)$ time per operation~\cite{AT07}, so an exponential gap remains (\cref{sec:open}).

\Cref{thm:main} is a consequence of a trade-off between lookups and insertions.

\begin{theorem}[fast lookups force slow insertions]
\label{thm:tradeoff}
Let $w = 2\lceil\log_2 N\rceil$ and let $d \ge 1$.
Consider a deterministic membership structure with $O(N)$ cells in which every lookup makes at most $d$ probes.
If $N$ is large enough, then some sequence of at most $N$ insertions into the empty structure changes the contents of memory cells at least $N^{1+\eps_d}$ times, where $\eps_d = 2^{-O(2^d)}$ depends only on $d$.
\end{theorem}

So if lookups take constant time, insertions take polynomial time on average.
This is tight in form: for every constant $t$, Hagerup, Miltersen and Pagh~\cite{HMP01} give a deterministic dictionary with lookup time $O(t)$ and insertion time $O(N^{1/t})$.
The exponents are far apart, however (\cref{sec:open}).
The trade-off remains true when lookups make $d$ probes only on average (\cref{thm:general}).
\Cref{thm:main} then follows by balancing.
A structure with amortized time $T$ has lookups of amortized cost $T$, so its insertions cost $N^{\eps_d}$ with $d \approx 2T$, and $N^{\eps_d}$ is larger than $T$ unless $T = \Omega(\log\log\log N)$.
\Cref{tab:known} summarizes the situation.

\begin{table}[ht]
\centering
\caption{Deterministic structures for a set of $N$ keys of $2\log_2 N$ bits in $O(N)$ words. The lower bounds are \cref{thm:tradeoff,thm:main}. With randomness, all operations take $O(1)$ time~\cite{DKM94,ANS10}.}
\label{tab:known}
\vspace{0.3em}
{\small\setlength{\tabcolsep}{4pt}%
\begin{tabular}{@{}lll@{}}
\toprule
 & Insertions, if lookups take $O(1)$ time & All operations, amortized \\
\midrule
Best upper bound & $O(N^{\eps})$ for every constant $\eps > 0$~\cite{HMP01} & $O\bigl((\log\log N)^2/\log\log\log N\bigr)$~\cite{AT07} \\
Lower bound (this paper) & $N^{\eps_d}$ for $d$ probes, with $\eps_d = 2^{-O(2^d)}$ & $\Omega(\log\log\log N)$ \\
\bottomrule
\end{tabular}}
\end{table}

\paragraph{The form of the lower bound.}
Both theorems hold in a strong form: the task is as easy, and the cost measure as generous, as one could ask for.
\begin{itemize}[leftmargin=2em,itemsep=1pt,topsep=3pt]
  \item \emph{Lookups return one bit.}
  A dictionary that stores a value with each key can answer membership queries, so the lower bounds hold for dictionaries.
  The converse fails, and membership is the harder problem for a lower bound (\cref{sec:hard}).
  \item \emph{There are no deletions.}
  The hard sequences consist of insertions of distinct keys and of lookups.
  \item \emph{Lookups may write.}
  A lookup may reorganize the memory.
  \item \emph{Insertions pay only for changes.}
  In \cref{thm:tradeoff} an insertion may read as many cells as it likes.
  \item \emph{Preprocessing and long sequences.}
  Both bounds allow arbitrary free preprocessing of the empty structure.
  With deletions, repeating the hard sequence and deleting the inserted keys after each round yields arbitrarily long hard sequences of the same amortized cost, so no start-up cost $P(N)$, however large, lets a structure run fast afterwards (\cref{cor:long}).
  Without deletions, an additive cost of $O(N^{1+\eps})$ does allow $O(1/\eps)$ amortized time on long sequences~\cite{HMP01}.
\end{itemize}

\paragraph{Key lengths and headroom.}
\Cref{thm:main,thm:tradeoff} use keys of $2\log_2 N$ bits, but any key length works as long as it stays away from two easy extremes.
Changing the word length $w$ pulls the problem in opposite directions: a smaller $w$ shrinks the universe of $2^w$ possible keys, while a larger $w$ widens every cell of the memory.
At both ends, deterministic structures achieve constant time in linear space:
\begin{itemize}[leftmargin=2em,itemsep=1pt,topsep=3pt]
  \item \emph{Short keys.}
  When $w \le \log_2 N + O(\log\log N)$, the universe has only $2^w/N = w^{O(1)}$ elements per key.
  The first $\log_2 N$ bits of a key select a bucket among $O(N)$ cells.
  If $2^w/N \le w$, that bucket is a single cell storing one bit for each remaining possibility; if $2^w/N \le w^c$ for a constant $c$, a trie of height $O(c)$ whose nodes are single cells takes $O(1)$ amortized time (\cref{app:short}).
  \item \emph{Long keys.}
  When $w = N^{\Omega(1)}$, the set itself has only $N = w^{O(1)}$ keys.
  The dynamic fusion trees of P\u{a}tra\c{s}cu and Thorup~\cite{PT14} take $O(\log_w N)$ time per operation, which is $O(c) = O(1)$ when $N \le w^c$.
\end{itemize}
Both structures succeed because one of the two basic counts, the size $N$ of the set or the number $2^w/N$ of universe elements per key, is at most a constant power of $w$.
Between the two ends, both counts grow faster than every fixed power of $w$.
To measure by how much, write the smaller of the two as $w^\Phi$:
\[
  \Nhat := \min\Bigl(N,\; \frac{2^w}{N}\Bigr)
  \qquad\text{and}\qquad
  \Phi := \log_w \Nhat = \frac{\min(\log_2 N,\; w - \log_2 N)}{\log_2 w}.
\]
We call $\Phi$ the \emph{headroom}: it is the largest exponent for which both $N$ and $2^w/N$ are at least $w^\Phi$, or equivalently the height of a $w$-ary tree with $\Nhat$ leaves.

\begin{theorem}[all key lengths]
\label{thm:lengths}
Let $w \ge \log_2 N$, with headroom $\Phi$.
\begin{enumerate}[label=\textup{(\alph*)},leftmargin=2.2em,itemsep=2pt,topsep=3pt]
  \item If $\Phi$ is at least a suitable absolute constant, then every deterministic membership structure with $O(N)$ cells has a sequence of at most $2N$ insertions and lookups, starting from the empty set, on which it makes $\Omega(N \log\log \Phi)$ cell probes.
  \item If $\Phi = O(1)$, then there is a deterministic membership structure with $O(N)$ cells that performs every sequence of at most $2N$ insertions, deletions and lookups, starting from the empty set, with $O(N)$ cell probes.
\end{enumerate}
\end{theorem}

\begin{figure}[ht]
\centering
\begin{tikzpicture}[x=1cm,y=1cm,font=\small,>=Stealth]
  \fill[softteal!75] (0,0) rectangle (2.9,2.35);
  \fill[softred!55]  (2.9,0) rectangle (10.7,2.35);
  \fill[softteal!75] (10.7,0) rectangle (13.6,2.35);
  \draw[neutralgray!60] (2.9,0) -- (2.9,2.35);
  \draw[neutralgray!60] (10.7,0) -- (10.7,2.35);
  \draw[accentteal!80!black, densely dashed] (0,0.87) -- (13.6,0.87);
  \node[right, font=\scriptsize, text=accentteal!80!black] at (13.68,0.87) {$\Phi = O(1)$};
  \draw[very thick, accentblue] (0,0) -- (6.8,2.05);
  \draw[very thick, accentblue]
    (6.8,2.05) .. controls (8.3,1.48) and (9.5,1.10) .. (10.7,0.87)
               .. controls (11.7,0.68) and (12.6,0.54) .. (13.6,0.42);
  \fill[accentred] (6.8,2.05) circle (2.0pt);
  \node[font=\scriptsize, text=accentblue, above left, inner sep=1pt] at (5.15,1.58) {$\log_w(2^w/N)$};
  \node[font=\scriptsize, text=accentblue, above right, inner sep=1pt] at (8.55,1.46) {$\log_w N$};
  \node[align=center, font=\scriptsize, text=accentteal!80!black] at (1.45,1.76) {constant time\\[1pt](\cref{app:short})};
  \node[align=center, font=\scriptsize, text=accentred!90!black] at (6.8,0.44) {no constant time: $\Omega(\log\log\Phi)$ per operation\\[1pt](\cref{thm:lengths}(a))};
  \node[align=center, font=\scriptsize, text=accentteal!80!black] at (12.15,1.76) {constant time\\[1pt]\cite{PT14}};
  \draw[->, thick] (0,0) -- (14.15,0) node[right, font=\footnotesize] {$w$};
  \draw[->, thick] (0,0) -- (0,2.62) node[above, font=\footnotesize] {$\Phi$};
  \foreach \x/\lbl in {0/{$\log_2 N$}, 2.9/{$\log_2 N + O(\log\log N)$}, 6.8/{$2\log_2 N$}, 10.7/{$N^{\Omega(1)}$}} {
    \draw[thick] (\x,0) -- (\x,-0.11);
    \node[below, font=\scriptsize] at (\x,-0.13) {\lbl};
  }
\end{tikzpicture}
\caption{The headroom $\Phi = \log_w \min(N, 2^w/N)$ as a function of the key length $w$ (schematic, not to scale). It rises as $\log_w(2^w/N)$ on the left, peaks around $w = 2\log_2 N$ (dot, \cref{thm:main,thm:tradeoff}), and falls as $\log_w N$ on the right. Constant amortized time in linear space is possible precisely when $\Phi = O(1)$.}
\label{fig:lengths}
\end{figure}
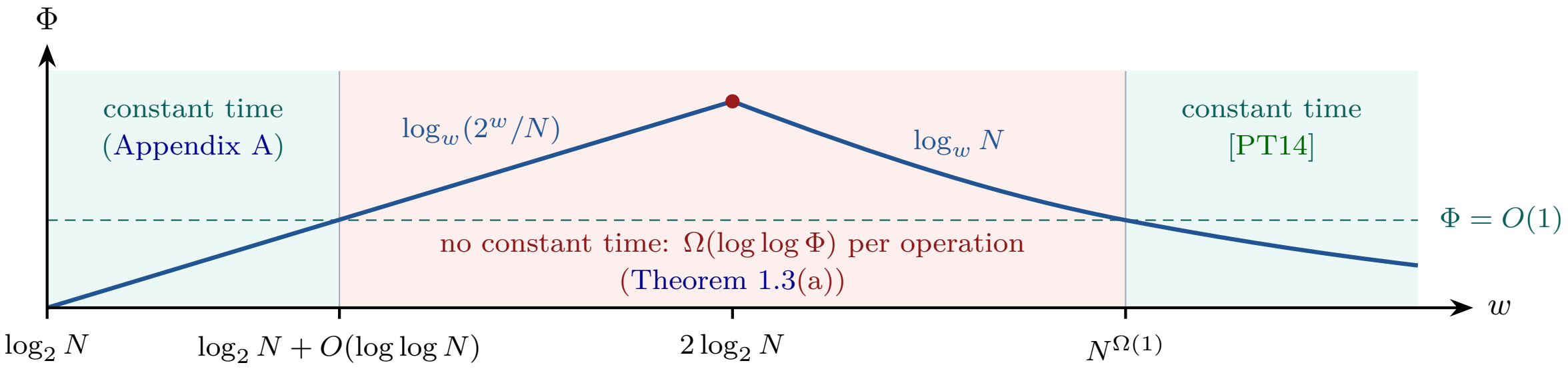

So constant amortized time is possible if and only if the headroom is bounded (\cref{fig:lengths}).
As $w$ increases from $\log_2 N$, the headroom starts at $0$, rises to its peak around $w = 2\log_2 N$, where $N$ and $2^w/N$ match and $\Phi = (1 - o(1))\log_2 N/\log_2\log_2 N$, and falls back to $O(1)$ once $w = N^{\Omega(1)}$.
At the peak, part~(a) becomes \cref{thm:main}.
Written in terms of $N$ and $w$ directly, $\Phi \to \infty$ precisely when $w - \log_2 N$ grows faster than $\log\log N$ and $w = N^{o(1)}$ (\cref{obs:phi}).

The same headroom governs the lower bound for a matching reason.
As the adversary removes probes one by one, it loses factors polynomial in $w$ at each step and needs room both in the number $N$ of keys it may insert and in the number $2^w/N$ of universe elements per key; so the number of steps it can sustain grows with $\Phi$.
Likewise, the trade-off of \cref{thm:tradeoff} holds for other key lengths with $\Nhat^{\eps_d}$ in place of $N^{\eps_d}$, whenever $\Phi$ is large enough (\cref{thm:general}).

\paragraph{Space.}
For keys of $O(\log N)$ bits, the restriction to linear space matters: with $N^{1+\eps}$ cells, a trie performs every operation in $O(1/\eps)$ time.
Our bounds survive a little extra space.
With $N^{1+\eps}$ cells and $w = 2\lceil\log_2 N\rceil$ they give $\Omega(\log\log(1/\eps))$ amortized time (\cref{cor:space}).

\subsection{Why the problem is hard}
\label{sec:hard}

Three features of the problem defeat the usual approaches.

\paragraph{There is no hard distribution.}
Cell-probe lower bounds for dynamic problems are usually proved by fixing a distribution over sequences of operations and showing that every data structure is slow on average~\cite{FS89,PD06}.
Such a proof applies to randomized data structures as well.
For dictionaries it cannot work.
A hash table with a random hash function performs every fixed sequence in $O(1)$ expected time per operation, so by averaging~\cite{Yao77}, for every distribution over sequences some fixed hash function is good, and this gives a deterministic structure with $O(1)$ expected time per operation.
A lower bound must come from an adversary that looks at the data structure, and at the current contents of its memory, before it chooses the next operation.
Against a deterministic structure this is no extra power: the choices of the adversary are determined by the structure, so in the end there is one fixed bad sequence.
A randomized structure is safe because the adversary cannot see its random choices.

\paragraph{Amortization.}
A structure with good amortized time may be slow on a few operations.
It can rebuild itself from time to time, and a lookup can reorganize the memory for later lookups.
An adversary gains nothing by forcing one expensive operation.

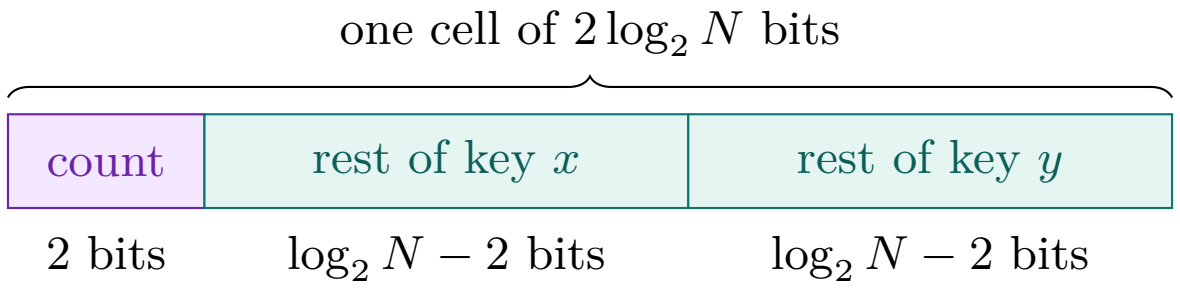
\begin{figure}[ht]
\centering
\begin{tikzpicture}[x=1cm,y=1cm,font=\small]
  \fill[softpurple, draw=accentpurple] (0,0) rectangle (1.3,0.62);
  \node[font=\footnotesize, text=accentpurple] at (0.65,0.31) {count};
  \fill[softteal, draw=accentteal] (1.3,0) rectangle (4.5,0.62);
  \node[font=\footnotesize, text=accentteal!80!black] at (2.9,0.31) {rest of key $x$};
  \fill[softteal, draw=accentteal] (4.5,0) rectangle (7.7,0.62);
  \node[font=\footnotesize, text=accentteal!80!black] at (6.1,0.31) {rest of key $y$};
  \draw[decorate, decoration={brace, amplitude=4pt, raise=2pt}] (0,0.66) -- (7.7,0.66)
    node[midway, above=6pt, font=\footnotesize] {one cell of $2\log_2 N$ bits};
  \node[below, font=\footnotesize] at (0.65,-0.05) {$2$ bits};
  \node[below, font=\footnotesize] at (2.9,-0.05) {$\log_2 N - 2$ bits};
  \node[below, font=\footnotesize] at (6.1,-0.05) {$\log_2 N - 2$ bits};
\end{tikzpicture}
\caption{Why membership is harder to bound than key-value storage. For keys of $2\log_2 N$ bits, a cell indexed by the first $\log_2 N + 2$ bits of a key can hold the remaining bits of two keys. Two keys that collide in a cell cost nothing.}
\label{fig:packing}
\end{figure}

\paragraph{One-bit answers.}
For a dictionary that stores a $w$-bit value with each key there is an obvious obstacle to very fast lookups.
Two keys whose lookups read the same single cell cannot both find their values in it.
Counting such collisions rules out lookups with one probe.
Membership has no such obstacle (\cref{fig:packing}).
Let $w = 2\log_2 N$.
Send each key to one of $4N$ cells according to its first $\log_2 N + 2$ bits, and store in that cell the remaining $\log_2 N - 2$ bits of each key sent there.
A cell has room for two keys.
A random set of $N^{0.6}$ keys sends no three keys to the same cell, with high probability, and can then be stored with one-probe lookups.
So collisions of pairs of keys prove nothing about membership, and our argument has to continue until lookups read no cells at all.

\subsection{The proof in brief}
\label{sec:brief}

By a simple reduction, a lookup that makes at most $d$ probes is a decision tree of depth $d$ over the contents of the memory, one tree for every key.
The adversary inserts keys.
After each batch of insertions the structure must have changed the memory so that the trees of the inserted keys answer ``present'', and we count the cells it changes.
We show by induction on $d$ that the adversary can force many changes.

For the induction we give the structure, in addition to the memory, a short string of \emph{advice}.
The trees may depend on the advice, and the structure may change the advice for free.
The induction step removes one probe from the lookups and makes the advice longer.
At depth zero a lookup sees only the advice, and advice that is much shorter than the number of inserted keys cannot tell which random keys were inserted.
In the language of lower bounds for static data structures, the advice consists of published bits, and the induction step is a cell-probe elimination~\cite{PT06}.
The difficulty here is that the structure is dynamic.

The step that removes a probe has the following form.

\paperbox{accentteal}{softteal!45}{Removing the first probe}{%
\begin{enumerate}[leftmargin=1.5em,itemsep=1pt,topsep=1pt,parsep=0pt]
  \item \emph{Pin.} Copy the contents of a few cells into the advice. A key whose first probe goes to a pinned cell now needs one probe fewer.
  \item \emph{Chase.} The structure can escape by changing the advice so that first probes go to other cells. This costs it nothing. After each escape we record the new state as a snapshot and pin its first cells as well.
  \item \emph{Replay.} After many escapes during which few cells changed, a typical key has many possible first cells, one for each snapshot. A small random set of cells contains one of them for a large part of the keys. With the contents of this set and a list of the few changed cells in the advice, the lookup of the snapshot can be replayed on the old memory without its first probe.
\end{enumerate}}

\noindent
The structure is caught either way.
If it stops escaping, it has become a structure of depth $d - 1$ on the keys that go through pinned cells, and the adversary for depth $d - 1$ makes it change many cells.
If it escapes many times without changing many cells, the replay turns it into a structure of depth $d - 1$ on a large part of all keys, and the adversary for depth $d - 1$ is applied once more.

One point needs care, and it is the reason why the argument works for membership without deletions.
The replayed state has the old memory, but it answers for each key like one of the snapshots, and the snapshots were taken later, after more keys had been inserted.
So it is correct for no single set.
It errs in one direction only: keys are never deleted, so every snapshot answers ``present'' for all keys that were in the set when the chase began.
We therefore relax correctness: a state may answer ``present'' for a bounded number of absent keys, but never ``absent'' for a present key.
With this notion the replayed state is acceptable for the set as it was when the chase began.

The adversary for depth $d - 1$ is used twice in each step, once inside the other.
This squares the parameters with every probe that is removed.
It is the source of the double exponential in \cref{thm:tradeoff} and of the triple logarithm in \cref{thm:main}.

The plan of this induction is not new.
Sundar~\cite{Sun91} used it in 1991 for a restricted class of hashing schemes, with a cost measure that charges a scheme whenever it sends lookups to other cells.
In the cell-probe model, sending lookups to other cells is free.
The chase and the replay are our way of dealing with this (\cref{sec:related}).

\subsection{Related work}
\label{sec:related}

\paragraph{Deterministic dictionaries.}
The best deterministic dictionaries are far from constant time.
Exponential search trees~\cite{AT07} take $O(\sqrt{\log N/\log\log N})$ time per operation for every word length, and $O\bigl((\log\log N)^2/\log\log\log N\bigr)$ for keys of $O(\log N)$ bits.
With lookups in time $O(t)$, insertions take time $O(N^{1/t})$~\cite{HMP01}.
For keys of $N^{\Omega(1)}$ bits, dynamic fusion trees take constant time~\cite{PT14}.

\paragraph{Lower bounds for restricted algorithms.}
Along with their randomized dictionary, Dietzfelbinger et al.~\cite{DKM94} proved a tight bound of $\Theta(\log N)$ on the amortized time of a class of deterministic hashing schemes.
Mehlhorn, N\"aher and Rauch~\cite{MNR89} proved $\Theta(\log\log N)$ for a larger class that includes search trees.
Sundar~\cite{Sun91} observed that these models allow cells of unbounded size.
He considered \emph{multilevel hashing schemes} with cells of $b$ bits: the memory is organized in levels, and a search reads one location on each level, beginning with a root location.
For these schemes he proved an amortized lower bound of $\Omega(\log(\log N/\log b))$, which is $\Omega(\log\log N)$ for universes of size $N^{\Theta(\log\log N)}$.
His proof is an induction on the number $r$ of probes of a search, and it gives a worst-case trade-off of the same form as \cref{thm:tradeoff}: searches with worst-case cost $r$ force updates of worst-case cost $\Omega(N^{1/2^r}/b)$.
Sundar's cost measure, the \emph{refresh cost}, charges an operation for the locations that newly lie on the search path of a stored key.
So the scheme pays when it reroutes searches, even if it changes no contents.
He remarks that a lower bound for the number of locations whose \emph{contents} change ``would translate into a similar lower bound for the problem in the cell probe model'', and adds: ``We believe that such a lower bound exists, but we can only prove a lower bound under the refresh cost model.''
\Cref{thm:tradeoff} is such a bound, for arbitrary structures, with a much worse exponent: $2^{-O(2^d)}$ instead of $2^{-r}$ (for single-level schemes, with two probes per search, Sundar notes an $\Omega(N^\alpha)$ bound on content changes as well).
The restricted models do not capture all algorithms: exponential search trees~\cite{AT07} beat the $\Theta(\log N)$ bound of~\cite{DKM94}.

\paragraph{Our proof and Sundar's.}
The plan of our proof is close to the plan of Sundar's.
He, too, generalizes the schemes so that the content of the root location determines a working subset of the universe (with an uncharged advice location answering outside it); this corresponds to our advice and our active keys.
His induction step splits into two phases, each invoking the adversary for $r - 1$ probes: a \emph{narrow} phase moves the most used second-level locations into the root, which is our pinning, and when the scheme avoids heavy locations a \emph{wide} phase follows the sequence of root hash functions.
If that sequence moves many keys it pays a large refresh cost at once; if it moves few keys, a random sample of second-level locations is moved into the root for the second recursive call.
In the cell-probe model rerouting keys is free, and a cell need not store full keys at all.
This is the obstacle of \cref{sec:obstacle}: our pinning groups cells by load to handle heavy and light cells together, and the chase and the replay of \cref{sec:remedy} take the place of the refresh cost.

\paragraph{Cell-probe lower bounds.}
The standard techniques for dynamic problems, the chronogram method~\cite{FS89} and information transfer~\cite{PD06}, prove lower bounds against a fixed distribution of inputs, and such bounds hold for randomized structures as well (\cref{sec:hard}).
Lower bounds for dictionaries that hold for randomized structures are known when the space is close to the information-theoretic minimum~\cite{LLYZ23}; they are consequences of the space restriction and do not apply to structures with $O(N)$ words.
Published bits and cell-probe elimination were introduced for static predecessor search~\cite{PT06}.

\paragraph{Randomness and failure probability.}
For keys of $(1+\Theta(1))\log_2 N$ bits, Kuszmaul~\cite{Kus22} gives succinct constant-time dictionaries with per-operation failure probability $N^{-N^{1-\eps}}$ (for any constant $\eps > 0$) using $O(N)$ random bits, or $1/\operatorname{poly}(N)$ using $\widetilde{O}(\log N)$ random bits.
In contrast, \cref{thm:main} rules out deterministic constant time, even amortized and with $O(N)$ words.

\subsection{Organization and verification}

\Cref{sec:model} defines the model and the game between a player and an adversary, and reduces \cref{thm:tradeoff} to the game.
\Cref{sec:overview} contains the warm-up and the ideas: the case without probes, a first probe that cannot move, the difficulty when it can, and the remedy.
\Cref{sec:tools} proves the two lemmas behind ``pin'' and ``replay''.
\Cref{sec:induction} carries out the induction.
\Cref{sec:proofs} returns to data structures: it treats amortized lookups and proves the theorems stated above.
\Cref{sec:open} lists open problems.
The first four subsections of \cref{sec:overview} contain all the ideas; the remainder of the paper makes them precise.

\paragraph{Formal verification.}
Every numbered theorem, observation, corollary, and upper bound in this paper, together with symmetric transfers to the word RAM, has been formalized and checked in Lean~4 on top of \texttt{cslib-frontier}.
\Cref{app:lean} summarizes the formalization, the checking process, and the exact correspondence with the text.

\paragraph{AI Disclosure.}
The proofs and Lean~4 formalization were generated by an automated proof-search system under light human steering, iteratively asking it to build upon previous results toward stronger claims.
Human effort focused on verifying, simplifying, and rewriting the paper for presentation (the initial unified draft was $100$ pages).

\section{The model and the game}
\label{sec:model}

This section fixes the model and turns the lower bound into a game.
A \emph{player} plays the role of the data structure, and an adversary inserts keys.

\subsection{Data structures}

Throughout, $N \ge 2$ is an integer, the largest number of keys in the set, $w \ge \log_2 N$ is an integer, the word length, and $S = CN$ is the number of memory cells, for an integer $C \ge 1$.
Let $\W := \{0,1\}^w$ be the set of words.
Keys are words.
A \emph{memory} is a vector $M \in \W^S$, and $M(c)$ is the content of cell $c$.
For two memories $M$ and $M'$ we write $\dist(M, M')$ for the number of cells in which they differ.

A \emph{structure} assigns a finite decision tree to each of the operations $\Insert(x)$, $\Lookup(x)$ and $\Delete(x)$, for every key $x$.
An inner node of a tree either reads a cell and branches on its content, or writes a fixed word into a cell.
A leaf of the tree of a lookup carries an answer, $0$ or $1$.
To perform an operation, the structure follows the tree of the operation on the current memory.
The inner nodes on the path are the \emph{probes} of the operation, and their number is its cost.
The trees are arbitrary, so the structure can compute anything from what it has read, and it keeps no information between operations except in the memory.
At the beginning the memory has a fixed content, which represents the empty set.

The lower bounds use only two kinds of operations.
In this paper a \emph{sequence} is a finite sequence of insertions and lookups in which no key is inserted twice and at most $N$ keys are inserted.
A sequence is applied to the initial memory.
The structure is \emph{correct} on a sequence if every lookup in it answers $1$ when its key has been inserted before, and $0$ otherwise.
An operation \emph{changes} a cell if the content of the cell after the operation differs from its content before.
Deletions appear only in \cref{cor:long} and in the upper bound of \cref{app:short}; there sequences may also contain deletions, the set contains at most $N$ keys after every step, and every lookup must answer $1$ if its key is currently in the set and $0$ otherwise.

\subsection{Lookups as read-only trees}

A lookup may write, and it may probe the same cell several times.
For its answer, only the cells that it reads before it has touched them matter.
A \emph{read-only tree} is a decision tree without write nodes whose leaves carry answers.
Its \emph{depth} is the largest number of read nodes on a path from the root to a leaf, and $R(M)$ denotes the answer of the read-only tree $R$ on the memory $M$.

\begin{lemma}[lookups as read-only trees]
\label{lem:readonly}
Let $d \ge 0$.
For every key $x$ there is a read-only tree $R_x$ of depth at most $d$ with the following property.
If $\Lookup(x)$ makes at most $d$ probes on a memory $M$, then $R_x(M)$ is the answer of $\Lookup(x)$ on $M$.
\end{lemma}

\begin{proof}
Simulate the tree of $\Lookup(x)$ and keep a table of the cells that have been read or written so far, with their current contents.
A write updates the table.
A read of a cell in the table is answered from the table.
A read of a cell that is not in the table becomes a read node of $R_x$, and its answer is entered into the table.
After $d$ read nodes on a path, replace every further read node by a leaf with answer $0$.
The result is a read-only tree of depth at most $d$.
If $\Lookup(x)$ makes at most $d$ probes on $M$, then the simulation on $M$ passes at most $d$ read nodes and reaches no replaced node.
At every step the table agrees with the memory of the real execution, and the cells outside the table still have their contents from $M$.
So the two answers are the same.
\end{proof}

\subsection{Schemes, advice and valid states}

Each step of the induction removes the first probe of the lookups, and this leads out of the world of data structures in three ways.
\emph{Advice.}
The contents of the pinned cells are given to the trees for free.
We call this information advice, and the player may replace it at no cost.
\emph{Active keys.}
Only the keys whose first probe is pinned lose a probe.
The other keys are dropped, and the density $\rho$ is the fraction of the keys that are kept.
\emph{One-sided errors.}
A replayed state mixes snapshots that were taken at different times.
It may answer $1$ for a key that is absent, but never $0$ for a key that is present.
The next two definitions make this precise, and \cref{sec:overview} explains where the three features come from.

\begin{definition}[scheme]
\label{def:scheme}
Let $U \subseteq \W$ be a set of keys, let $L \ge 0$ be an integer, and let $B \ge 0$ and $0 < \rho \le 1$ be real numbers.
A \emph{scheme of depth $L$ on $U$ with $B$ bits of advice and density $\rho$} consists of
\begin{itemize}[leftmargin=2em,itemsep=1pt,topsep=3pt]
  \item a set $V$ of at most $2^B$ \emph{advice strings};
  \item for every $v \in V$, a set $F(v) \subseteq U$ of \emph{active} keys with $|F(v)| \ge \rho|U|$;
  \item for every $v \in V$ and every $x \in F(v)$, a read-only tree $R^v_x$ of depth at most $L$.
\end{itemize}
A \emph{state} of the scheme is a pair $(M, v)$ of a memory $M$ and an advice string $v \in V$.
\end{definition}

In the state $(M, v)$ the scheme answers $R^v_x(M)$ for an active key $x$, and it gives no answer for the other keys.
The advice stands for information that the data structure can change at no cost.
The set of active keys depends on the advice but not on the memory.
We write $L$ for the depth of a scheme.
In the induction it starts at the number $d$ of probes of the lookups and goes down to $0$.

\begin{definition}[valid state]
\label{def:valid}
Let $X \subseteq \W$ and let $\Lambda \ge 1$.
A state $(M, v)$ is \emph{$\Lambda$-valid for $X$} if
\begin{enumerate}[label=\textup{(\roman*)},leftmargin=2.4em,itemsep=1pt,topsep=3pt]
  \item $R^v_x(M) = 1$ for every $x \in X \cap F(v)$, and
  \item $R^v_x(M) = 1$ for at most $\Lambda N$ keys $x \in F(v)$.
\end{enumerate}
\end{definition}

The first condition says that there are no false negatives.
The second condition allows false positives, but at most $\Lambda N$ of them.
A state that answers correctly for a set $X$ of at most $N$ keys is $1$-valid for $X$.
Condition~(ii) cannot be dropped: a state that answers $1$ for every key has no false negatives for any set.
Apart from the count, the definition has no condition for the keys outside $X$.
This makes validity monotone.

\begin{observation}
\label{obs:monotone}
If a state is $\Lambda$-valid for $X$ and $X' \subseteq X$, then it is $\Lambda$-valid for $X'$.
\end{observation}

\paragraph{First cells.}
Let the depth be $L \ge 1$.
We assume that every tree $R^v_x$ begins with a read node.
This is no restriction: a tree that is a single leaf can be replaced by a read of cell~$1$ that leads to this leaf on every branch.
We write $a(x, v)$ for the cell that $R^v_x$ reads first.
For two advice strings we count the keys that are active for both and have the same first cell:
\[
  \agree(v, v') := \bigl|\{x \in F(v) \cap F(v') : a(x, v) = a(x, v')\}\bigr|.
\]

\subsection{The game}

In the game an adversary inserts keys in batches, and a player maintains a state of a scheme.
The adversary chooses the batches one at a time and sees the states of the player before it chooses the next batch.
The player answers every batch with a new state.
It pays for every cell in which the new memory differs from the old one, and it replaces the advice for free.
The adversary wins if a state of the player is not valid for the current set, or if the player has paid too much.

Formally, fix a scheme $\Sch$ on $U$, a set $X_0 \subseteq \W$ of keys that are already present, and a number $N' \ge 1$ of keys that may be inserted, with $|X_0| + N' \le N$.
A \emph{batch} is a nonempty set of keys of $U$.
A \emph{history} is a sequence $H = (Y_1, \dots, Y_k)$ of $k \ge 0$ batches that are disjoint from each other and from $X_0$ and contain at most $N'$ keys in total.
After the history the set is $X_H := X_0 \cup Y_1 \cup \dots \cup Y_k$.
For $k \ge 1$ we write $H^-$ for the history $(Y_1, \dots, Y_{k-1})$.

\begin{definition}[player]
\label{def:player}
A \emph{player} for $(\Sch, X_0, N')$ assigns to every history $H$ a state $(M_H, v_H)$ of $\Sch$, and to every nonempty history a cost $c_H \ge \dist(M_{H^-}, M_H)$.
The \emph{cost of a history} is $\cost(H) := \sum_{H'} c_{H'}$, where $H'$ ranges over the nonempty prefixes of $H$.

Let $\Lambda \ge 1$ and $T \ge 1$.
The player \emph{survives} the history $H$, with respect to $\Lambda$ and $T$, if
\begin{enumerate}[label=\textup{(\roman*)},leftmargin=2.4em,itemsep=1pt,topsep=3pt]
  \item for every prefix $H'$ of $H$, including the empty history and $H$ itself, the state $(M_{H'}, v_{H'})$ is $\Lambda$-valid for $X_{H'}$, and
  \item $\cost(H) \le T N'$.
\end{enumerate}
\end{definition}

A structure with fast lookups is a player.
In the next lemma the scheme has no advice, and the cost counts the cells that insertions change.

\begin{lemma}[from structures to players]
\label{lem:structure-player}
Let $d \ge 1$, and let $\D$ be a structure in which, after every sequence of at most $N$ insertions, every lookup answers correctly and makes at most $d$ probes.
Let $\Sch$ be the scheme of depth $d$ on $\W$ that has a single advice string, for which all keys are active, and whose trees are the trees $R_x$ of \cref{lem:readonly}.
Then there is a player for $(\Sch, \emptyset, N)$ such that, for every history $H$,
\begin{itemize}[leftmargin=2em,itemsep=1pt,topsep=3pt]
  \item the state of the player is $1$-valid for $X_H$, and
  \item there is a sequence of $|X_H|$ insertions during which $\D$ changes cells at least $\cost(H)$ times in total.
\end{itemize}
\end{lemma}

\begin{proof}
Let $H = (Y_1, \dots, Y_k)$.
Let $\D$ insert the keys of $Y_1$ in increasing order, then the keys of $Y_2$, and so on.
Let $M_H$ be the memory at the end, and let $c_H$ be the number of cells changed by the insertions of the keys of $Y_k$, summed over these insertions.
By the triangle inequality, $c_H \ge \dist(M_{H^-}, M_H)$, and $\cost(H)$ is the total number of changes during the $|X_H|$ insertions.
After these insertions every lookup is correct and makes at most $d$ probes.
By \cref{lem:readonly}, $R_x(M_H) = 1$ exactly for the keys $x \in X_H$, and there are at most $N$ of them.
\end{proof}

\section{Warm-up and main ideas}
\label{sec:overview}

We prove by induction on the depth $L$ that no player survives every history, as long as its advice is much shorter than the number of keys that the adversary may insert (\cref{thm:induction}).
With \cref{lem:structure-player} this gives the trade-off of \cref{thm:tradeoff}.
This section explains the induction.
It contains complete proofs for lookups without probes and for lookups with one probe.
The rest of the section describes ideas, and \cref{sec:tools,sec:induction} contain the proofs.

\subsection{Depth zero}
\label{sec:depth-zero}

At depth zero the trees are leaves.
The answer for a key depends only on the advice, and the memory plays no role.
If the advice is short, it cannot tell which keys were inserted.

\begin{lemma}[depth zero]
\label{lem:base}
Consider a scheme of depth $0$ on $U$ with $B$ bits of advice and density $\rho$, and let $X_0$, $N'$ and $\Lambda$ be as in the game.
If $\rho|U| \ge 8\Lambda N$ and $B \le \rho N'$, then there is a batch $Y$ of $N'$ keys such that no state is $\Lambda$-valid for $X_0 \cup Y$.
In particular, no player survives the history $(Y)$.
\end{lemma}

\begin{proof}
Call an advice string $v$ \emph{admissible} if it answers $1$ for at most $\Lambda N$ active keys.
Only admissible advice strings occur in $\Lambda$-valid states.
For an admissible $v$, let $Z_v$ be the set of the active keys outside $X_0$ for which $v$ answers $0$.
Since $|X_0| \le N$,
\[
  |Z_v| \;\ge\; \rho|U| - \Lambda N - N \;\ge\; \tfrac{3}{4}\rho|U|.
\]
Choose $Y$ uniformly at random among the sets of $N'$ keys of $U \setminus X_0$; such sets exist, because $|U \setminus X_0| \ge 7N$.
A state with advice $v$ can be $\Lambda$-valid for $X_0 \cup Y$ only if $Y$ contains no key of $Z_v$, and
\[
  \Pr[Y \cap Z_v = \emptyset] \;\le\; \Bigl(1 - \frac{|Z_v|}{|U|}\Bigr)^{N'} \;\le\; e^{-\frac{3}{4}\rho N'}.
\]
There are at most $2^B \le 2^{\rho N'}$ advice strings, and $2 < e^{3/4}$.
So with positive probability $Y$ contains a key of $Z_v$ for every admissible $v$.
\end{proof}

\subsection{A first probe that cannot move}
\label{sec:pin}

\begin{figure}[t]
\centering
\begin{tikzpicture}[x=1cm,y=1cm,font=\small,>=Stealth]
  \node[anchor=west, font=\footnotesize\bfseries, text=accentteal] at (0.1,3.55) {(a) Pin};
  \foreach \i in {0,...,11} {
    \draw[neutralgray!70, fill=white] (0.2+0.5*\i,2.35) rectangle (0.7+0.5*\i,2.85);
  }
  \foreach \i in {2,5,9} {
    \draw[accentteal, fill=accentteal!30] (0.2+0.5*\i,2.35) rectangle (0.7+0.5*\i,2.85);
  }
  \foreach \k/\c in {0/0, 3/3, 5/6, 8/10, 10/11} {
    \fill[neutralgray!70] (0.45+0.55*\k,0.95) circle (1.8pt);
    \draw[->, neutralgray!60] (0.45+0.55*\k,1.04) -- (0.45+0.5*\c,2.31);
  }
  \foreach \k/\c in {1/2, 2/2, 4/5, 6/5, 7/9, 9/9} {
    \fill[accentteal] (0.45+0.55*\k,0.95) circle (1.8pt);
    \draw[->, accentteal] (0.45+0.55*\k,1.04) -- (0.45+0.5*\c,2.31);
  }
  \node[font=\footnotesize, text=accentteal!70!black] at (3.2,3.1) {pinned cells $Q$: their contents are in the advice};
  \node[font=\footnotesize, text=accentteal!70!black] at (3.2,0.5) {the keys of $U_Q$ need one probe fewer};
  \node[anchor=west, font=\footnotesize\bfseries, text=accentred] at (8.3,3.55) {(b) Escape};
  \foreach \i in {0,...,5} {
    \draw[neutralgray!70, fill=white] (8.4+0.5*\i,2.35) rectangle (8.9+0.5*\i,2.85);
    \draw[neutralgray!70, fill=white] (12.3+0.5*\i,2.35) rectangle (12.8+0.5*\i,2.85);
  }
  \foreach \i in {1,4} {
    \draw[accentteal, fill=accentteal!30] (8.4+0.5*\i,2.35) rectangle (8.9+0.5*\i,2.85);
  }
  \node[font=\footnotesize] at (9.9,3.1) {first table};
  \node[font=\footnotesize] at (13.8,3.1) {second table};
  \foreach \k/\a/\b in {0/1/0, 1/1/3, 2/4/2, 3/4/5, 4/2/1} {
    \fill[black!70] (10.95+0.45*\k,0.95) circle (1.8pt);
    \draw[->, accentteal] (10.95+0.45*\k,1.04) -- (8.65+0.5*\a,2.31);
    \draw[->, accentred, densely dashed] (10.95+0.45*\k,1.04) -- (12.55+0.5*\b,2.31);
  }
  \node[font=\footnotesize, text=accentteal!70!black, anchor=east] at (9.75,1.5) {advice $v$};
  \node[font=\footnotesize, text=accentred, anchor=west] at (13.95,1.5) {advice $v'$};
  \node[font=\footnotesize, text=accentred] at (11.85,0.5) {changing $v$ to $v'$ is free and avoids all pinned cells};
\end{tikzpicture}
\caption{(a)~Pinning. The contents of the cells in $Q$ are written into the advice. A key whose first probe goes to a pinned cell then has a tree of depth $L - 1$. (b)~Escape. If the first probes depend on the advice, the player changes the advice, and the first probes go elsewhere.}
\label{fig:overview}
\end{figure}
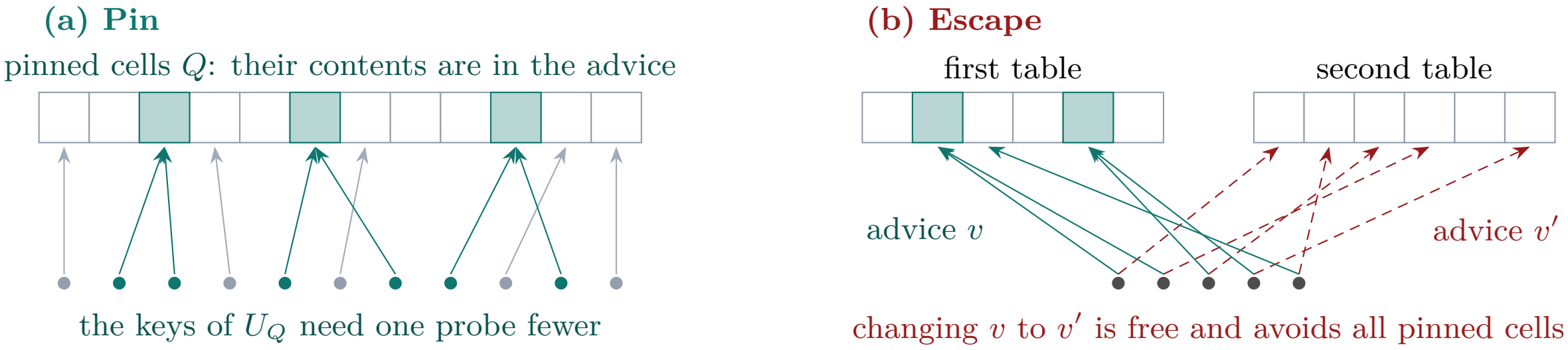

Now let the depth be $L \ge 1$, and suppose first that there is no advice.
Then the cell $a(x)$ that the tree of the key $x$ reads first is a fixed function of $x$.
Choose a set $Q$ of $q$ cells and write the contents of these cells into the advice.
We say that we \emph{pin} the cells of $Q$.
For a key $x$ with $a(x) \in Q$ the answer to the first read is now part of the advice, and the tree of $x$ loses its first node.
We obtain a scheme of depth $L - 1$ on the set $U_Q := \{x : a(x) \in Q\}$ with $qw$ bits of advice (\cref{fig:overview}(a)).
Every state of the old scheme gives a state of the new scheme with the same memory and with the same answers on $U_Q$.
If $Q$ consists of the $q$ cells that are the first cells of the most keys, then $U_Q$ contains at least a fraction $q/S$ of all keys.

For $L = 1$ this is already a proof.
Take a structure with one-probe lookups and keys of $2\log_2 N$ bits, and let $q := \lfloor N/w \rfloor$.
The new scheme has depth $0$, at most $N$ bits of advice and density $1$ on $U_Q$, and $U_Q$ has at least $(q/S)\,2^w \ge 8N$ keys if $N$ is large.
By \cref{lem:base} with $N' = N$, some set of $N$ keys of $U_Q$ has no valid state.
No memory represents this set.
So lookups with one probe are impossible in linear space, however expensive the insertions are.

For $L \ge 2$ the new scheme has depth $L - 1 \ge 1$, and it has advice.
Its first probes are the second probes of the structure.
They depend on the contents of the pinned cells, that is, on the advice.
So even if we start without advice, after one step we face first probes that depend on the advice.

\subsection{The obstacle: the first probe moves}
\label{sec:obstacle}

With advice, the first cell $a(x, v)$ of a key depends on the advice $v$, and the player may change the advice for free.
This defeats pinning.
Suppose that the scheme keeps two tables in two halves of the memory, and that one bit of the advice tells every tree in which table to begin (\cref{fig:overview}(b)).
If we pin cells of the first table, the player switches to the second table.
No first probe goes to a pinned cell any more, and the player has paid nothing.
We can neither forbid the switch nor charge for it: when the advice consists of the contents of pinned cells, the switch is a single write of the original structure.

The player does pay for the switch in another way.
At the moment of the switch the second table must be ready, that is, it must answer correctly for the present set.
So the player has been maintaining both tables.
Maintaining two tables is cheap, and so is maintaining a hundred.
But consider a player that switches $r$ times in a row, through $r + 1$ tables, and changes few cells while it does so.
Take a \emph{snapshot} of the state at the beginning and after each switch.
The $r + 1$ snapshots have almost the same memory, and they read it in $r + 1$ different ways: a typical key has $r + 1$ different first cells, one in each snapshot.
The remedy exploits this.

\subsection{The remedy: chase and replay}
\label{sec:remedy}

\paragraph{Chase.}
We keep a list of snapshots, which at first contains only the current state, and we pin cells for all snapshots in the list.
The player \emph{escapes} when its advice $v$ has few first cells in common with every snapshot in the list, that is, when $\agree(v, v') < \eps|U|$ for the advice $v'$ of every snapshot in the list, where $\eps$ is a small threshold.
As long as the player does not escape, a noticeable part of its first probes goes to cells of some snapshot, and we would like to treat it as a player of depth $L - 1$ on the keys with pinned first cells.
For this the pinned cells must be chosen well.
The player may move some of its first probes without escaping, and the pinned cells must still receive enough of them.
\Cref{lem:hitting} provides such a choice: it works for all advice strings that do not escape, at once.
Against a player that does not escape, the adversary for depth $L - 1$ forces many changes.
When the player escapes, we add its state to the list as a new snapshot, pin cells for it as well, and continue.
Because we pin cells for all snapshots in the list, a return to an earlier table is not an escape.

\paragraph{Replay.}
Suppose that the player has escaped $r$ times and has changed at most $D$ cells in the meantime.
We have snapshots $(M^{(0)}, v^{(0)}), \dots, (M^{(r)}, v^{(r)})$, and any two of their advice strings agree on few keys.
So a typical key has many different first cells, one for each snapshot in which it is active.
A random set $Z$ of about $S/(\rho r)$ cells therefore contains, for a constant fraction of the keys, the first cell in at least one snapshot.
Put into the advice the contents of $Z$ in $M^{(0)}$, the advice strings of all snapshots, and a list of the at most $D$ changes between consecutive snapshots.
From this advice and from the memory $M^{(0)}$ one can evaluate the tree of a key $x$ in a snapshot $j$ with $a(x, v^{(j)}) \in Z$ without its first probe.
Indeed, the advice gives the content in $M^{(j)}$ of every cell that lies in $Z$ or was changed, and all other cells have the same content in $M^{(0)}$ and in $M^{(j)}$.
This is \cref{lem:collapse}.
It gives a state of a scheme of depth $L - 1$ and density $\rho/3$, with the memory $M^{(0)}$ and with about $(r + 1)B + (S/(\rho r) + D)w$ bits of advice.
This is much less than $N$ if $r$ is large and $D$ is small.

\paragraph{One-sided errors.}
The state obtained by the replay answers for a key $x$ like some snapshot $j$, and snapshot $j$ was taken after further keys had been inserted.
So the new state answers $1$ for all keys that were present when the chase began, and also for some keys that were inserted during the chase.
It is correct for no single set.
But it is valid in the sense of \cref{def:valid} for the set at the beginning of the chase.
It has no false negatives, and it answers $1$ at most $(r + 1)\Lambda N$ times if every snapshot answers $1$ at most $\Lambda N$ times.
This is the reason for the definition of validity, and it is why the adversary never has to delete a key.

\subsection{The induction}
\label{sec:induction-overview}

The adversary for depth $L$ uses the adversary for depth $L - 1$ in two ways.

\emph{Inside the chase} it plays against the player restricted to the keys with pinned first cells.
This restricted player has depth $L - 1$.
The adversary for depth $L - 1$ makes it change many cells, unless it escapes.

\emph{Outside} it plays against the states produced by the replay.
They also have depth $L - 1$.
Each time this outer adversary asks for a batch of insertions, we pass the batch to the real player, start a chase, and continue until a replay succeeds.
The state produced by the replay is the answer to the outer adversary.
A chase that becomes too expensive is abandoned, and a new one is started.
All changes are changes made by the real player.
If the real player makes few changes in total, then few chases are abandoned, the replays succeed, and the states that they produce differ from each other in few cells.
This contradicts the lower bound for depth $L - 1$.

The two uses determine the parameters.
Measure all quantities in powers of a number $\beta$, and suppose that the adversary for depth $L - 1$ wins against a scheme of density $\beta^{-s}$ as long as the advice has at most $N/\beta^{As}$ bits, for some number $A$.
For the outer use the advice after the replay, which has about $Sw/r$ bits, must be this short.
This forces $r$ to be about $\beta^{A}$.
Then the pinned scheme has a small density: of the keys on which it is played, only a fraction of order $1/r^3 = \beta^{-3A}$ is guaranteed to have a pinned first cell.
So the inner use starts from density $\beta^{-3A}$, and it wins only if the advice has at most $N/\beta^{3A^2}$ bits.
This is what the adversary for depth $L$ can tolerate.
The exponent $A$ squares with every level, and it is $2^{O(2^L)}$ at depth $L$.

\section{Two lemmas on first probes}
\label{sec:tools}

This section proves the two lemmas behind the chase and the replay.
Both concern a scheme $\Sch$ of depth $L \ge 1$ on $U$ with $B$ bits of advice and density $\rho$, with the notation $a(x, v)$ and $\agree(v, v')$ of \cref{sec:model}.
Neither involves the game.
We use the following standard bounds.

\begin{fact}[Chernoff bounds~\cite{Hoe63}]
\label{fact:chernoff}
Let $Z$ be a sum of independent random variables with values in $[0, 1]$, and let $\mu := \mathbb{E}[Z]$.
Then $\Pr[Z \le \mu/2] \le e^{-\mu/8}$ and $\Pr[Z \ge 2\mu] \le e^{-\mu/3}$.
\end{fact}

\subsection{Pinned cells that tolerate small moves}

Fix an advice string $v_0$, the advice of a snapshot.
We want to pin a small set $Q$ of cells and to restrict the game to a set $U'$ of keys whose first cell under $v_0$ is pinned.
The choice must also serve every advice string $v$ that agrees with $v_0$ on at least $\eps|U|$ keys: many keys of $U'$ must have their first cell under $v$ in $Q$.

\begin{lemma}[pinning lemma]
\label{lem:hitting}
There is an absolute constant $c_0$ for which the following holds.
Let $v_0 \in V$, let $0 < \eps \le \rho/2$, let $1 \le q \le S$ be an integer, and put
\[
  u := \frac{\eps q}{S w}\,|U|.
\]
Assume that $q$ and $u$ are at least $c_0\, w (B + w)/\eps$.
Then there are a set $Q$ of at most $c_0\, wq$ cells and a set $U' \subseteq F(v_0)$ of keys with $u/c_0 \le |U'| \le c_0\, wu$ such that
\begin{enumerate}[label=\textup{(\alph*)},leftmargin=2.4em,itemsep=1pt,topsep=3pt]
  \item $a(x, v_0) \in Q$ for every $x \in U'$, and
  \item for every $v \in V$ with $\agree(v, v_0) \ge \eps|U|$, at least $\eps u/(c_0 w)$ keys $x \in U' \cap F(v)$ have $a(x, v) \in Q$.
\end{enumerate}
\end{lemma}

In words: we pin about $q$ of the $S$ cells and keep about a fraction $\eps q/S$ of the keys.
An advice string that agreed with $v_0$ on a fraction $\eps$ of all keys still sends a fraction of order $\eps/w^2$ of the kept keys to pinned cells.
Up to factors that are polynomial in $w$, nothing is lost.

\begin{figure}[t]
\centering
\begin{tikzpicture}[x=1cm,y=1cm,font=\small,>=Stealth]
  \draw[rounded corners=3pt, fill=softgray!70, draw=neutralgray!60] (0, 0.36) rectangle (4.25, 4.05);
  \node[font=\footnotesize\bfseries, text=accentblue] at (2.125, 3.72) {Classes of cells by load};
  \fill[softblue, draw=accentblue] (0.28, 1.08) rectangle (1.02, 3.12);
  \draw[accentblue!60] (0.28, 1.76) -- (1.02, 1.76);
  \draw[accentblue!60] (0.28, 2.44) -- (1.02, 2.44);
  \node[above, font=\tiny, text=accentblue] at (0.65, 3.15) {few cells};
  \node[below, font=\scriptsize] at (0.65, 1.02) {$m'$};
  \node[below, font=\scriptsize] at (2.86, 1.02) {$m''$};
  \fill[softamber, draw=accentamber] (1.42, 1.08) rectangle (2.18, 2.92);
  \foreach \y in {1.26,1.44,1.62,1.80,1.98,2.16,2.34,2.52,2.70} {
    \draw[accentamber!50] (1.42, \y) -- (2.18, \y);
  }
  \fill[accentred!35, draw=accentred] (1.47, 1.62) rectangle (2.13, 2.34);
  \node[font=\tiny\bfseries, text=accentred] at (1.80, 1.98) {$A_v$};
  \node[below, font=\scriptsize, text=accentamber!90!black] at (1.80, 1.02) {$m(v)$};
  \node[above, font=\tiny, text=accentamber!90!black] at (1.85, 2.95) {many cells};
  \fill[softblue, draw=accentblue] (2.56, 1.08) rectangle (3.16, 2.52);
  \foreach \y in {1.23,1.38,1.53,1.68,1.83,1.98,2.13,2.28,2.43} {
    \draw[accentblue!45] (2.56, \y) -- (3.16, \y);
  }
  \fill[neutralgray!25, draw=neutralgray, dashed] (3.44, 1.08) rectangle (3.94, 1.48);
  \node[below, font=\tiny, text=neutralgray] at (3.69, 1.02) {not large};
  \draw[->, very thick, accentblue] (4.35, 2.12) -- (5.08, 2.12);
  \node[above, font=\tiny, align=center, text=accentblue] at (4.715, 2.20) {Step 1:\\sample\\cells};
  \draw[rounded corners=3pt, fill=softgray!70, draw=neutralgray!60] (5.18, 0.36) rectangle (9.43, 4.05);
  \node[font=\footnotesize\bfseries, text=accentblue] at (7.305, 3.72) {Keys of the chosen cells};
  \fill[softblue, draw=accentblue] (5.68, 1.08) rectangle (6.48, 3.12);
  \node[font=\tiny, text=accentblue, align=center] at (6.08, 2.52) {kept\\whole};
  \node[below, font=\scriptsize] at (6.08, 1.02) {$P_{m'}$};
  \fill[softamber, draw=accentamber] (6.90, 1.08) rectangle (7.70, 2.08);
  \fill[accentred!35, draw=accentred] (6.95, 1.33) rectangle (7.65, 1.68);
  \node[font=\tiny\bfseries, text=accentred] at (7.30, 1.505) {$A_v$};
  \node[below, font=\scriptsize, text=accentamber!90!black] at (7.30, 1.02) {$P_{m(v)}$};
  \fill[softblue, draw=accentblue] (8.12, 1.08) rectangle (8.92, 1.92);
  \node[below, font=\scriptsize] at (8.52, 1.02) {$P_{m''}$};
  \draw[dashed, accentteal, thick] (5.43, 1.75) -- (9.18, 1.75);
  \node[above, font=\tiny, text=accentteal] at (8.52, 1.94) {$2\bar u$};
  \draw[->, very thick, accentteal] (9.53, 2.12) -- (10.26, 2.12);
  \node[above, font=\tiny, align=center, text=accentteal] at (9.895, 2.20) {Step 2:\\thin out\\keys};
  \draw[rounded corners=3pt, fill=softteal!45, draw=accentteal!60] (10.36, 0.36) rectangle (14.61, 4.05);
  \node[font=\footnotesize\bfseries, text=accentteal] at (12.485, 3.72) {The kept keys $U'$};
  \fill[softblue, draw=accentblue] (10.86, 1.08) rectangle (11.66, 2.10);
  \node[below, font=\scriptsize] at (11.26, 1.02) {$P'_{m'}$};
  \fill[softamber, draw=accentamber] (12.08, 1.08) rectangle (12.88, 1.99);
  \fill[accentred!35, draw=accentred] (12.13, 1.31) rectangle (12.83, 1.65);
  \node[font=\tiny\bfseries, text=accentred] at (12.48, 1.48) {$A_v$};
  \node[below, font=\scriptsize, text=accentamber!90!black] at (12.48, 1.02) {$P'_{m(v)}$};
  \fill[softblue, draw=accentblue] (13.30, 1.08) rectangle (14.10, 2.05);
  \node[below, font=\scriptsize] at (13.70, 1.02) {$P'_{m''}$};
  \draw[dashed, accentteal, thick] (10.61, 2.04) -- (14.36, 2.04);
  \node[above, font=\tiny, text=accentteal] at (12.485, 2.12) {about $\bar u$ keys in each class};
\end{tikzpicture}
\caption{The proof of \cref{lem:hitting}. Cells are grouped into classes by their load; a bar is the set of keys of a class, and a slice of a bar is one cell. An advice string $v$ that agrees with $v_0$ on many keys has many of these keys, the set $A_v$, in one large class $m(v)$. Step~1 keeps a class with at most $q$ cells whole and samples about $q/2$ cells from each other large class; afterwards every large class has at least $2\bar u$ keys (dashed line), where $\bar u = u/64$. Step~2 thins out the keys of every large class to about $\bar u$ keys, so that no class dominates and $A_v$ remains a fraction of order $\eps/w$ of its class.}
\label{fig:dyadic}
\end{figure}
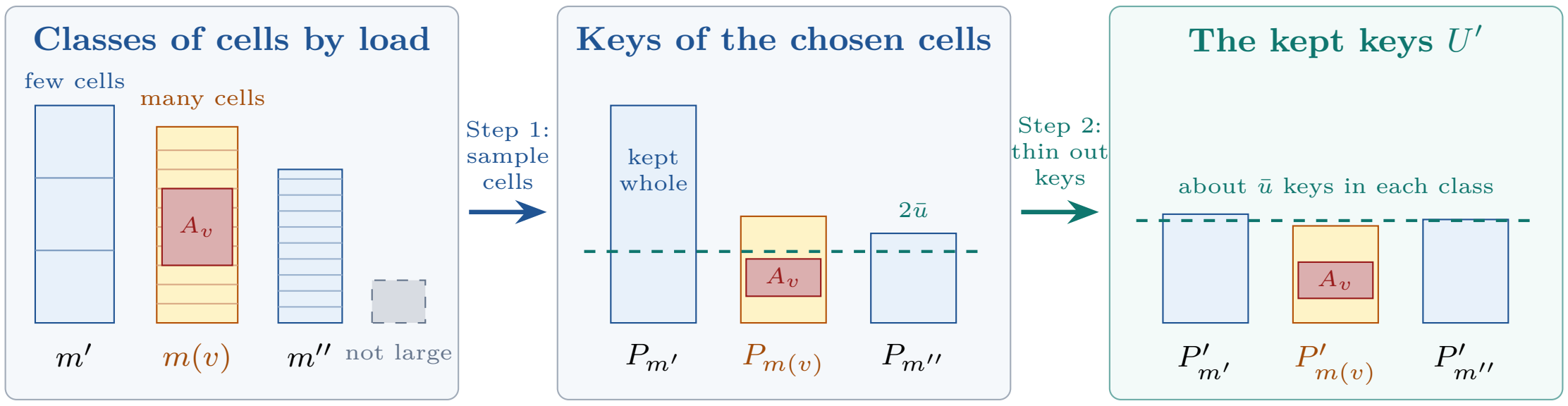

\paragraph{Why the choice is made in two steps.}
Call the number of keys of $F(v_0)$ with first cell $c$ the \emph{load} of $c$.
Neither of the two obvious choices of $Q$ works.
If $Q$ consists of the cells with the largest loads, then an advice string $v$ may agree with $v_0$ only on keys of cells with small loads.
If $Q$ is a uniformly random set of cells, it misses the few cells with large loads, and $v$ may agree with $v_0$ only there.
We therefore group the cells into $w + 1$ classes by their load, up to a factor of two, and sample the cells of each class separately (\cref{fig:dyadic}).
Within a class the loads are almost equal, and a random sample is representative.
A second difficulty remains.
A class with few cells is kept whole, and it may contribute far more keys than a class that is sampled.
An advice string that agrees with $v_0$ inside a sampled class would then account for a negligible fraction of the kept keys.
So in a second step we thin out the keys of every class to the same number.

\begin{proof}[Proof of \cref{lem:hitting}]
We prove the lemma with $c_0 := 2^{15}$.
Let $\bar u := u/64$.
By assumption, $q \ge 512\, w(B+w)/\eps$ and $\bar u \ge 512\, w(B+w)/\eps$.
Moreover $2^w \ge |U| \ge u \ge c_0$, so $w \ge 4$.

For a cell $c$ let $F_c := \{x \in F(v_0) : a(x, v_0) = c\}$.
The load $|F_c|$ is at most $|U| \le 2^w$.
For $m = 0, \dots, w$ let $C_m$ be the set of the cells with load in $[2^m, 2^{m+1})$, and let $W_m := \bigcup_{c \in C_m} F_c$ be the set of the keys of these cells.
The sets $W_0, \dots, W_w$ partition $F(v_0)$, and
\begin{equation}
\label{eq:class}
  2^m\,|C_m| \;\le\; |W_m| \;\le\; |U|.
\end{equation}
Call the class $m$ \emph{large} if $|W_m| \ge \eps|U|/(2(w+1))$.
The classes that are not large contain fewer than $\eps|U|/2$ keys in total.
Since $|F(v_0)| \ge \rho|U| \ge 2\eps|U|$, at least one class is large.

Let $V_0$ be the set of the advice strings $v$ with $\agree(v, v_0) \ge \eps|U|$.
For $v \in V_0$ let $A_v := \{x \in F(v) \cap F(v_0) : a(x, v) = a(x, v_0)\}$, so that $|A_v| \ge \eps|U|$.
More than half of the keys of $A_v$ lie in large classes, and there are at most $w + 1$ large classes.
So we can fix a large class $m(v)$ with
\begin{equation}
\label{eq:mv}
  |A_v \cap W_{m(v)}| \;\ge\; \frac{\eps\,|U|}{2(w+1)}.
\end{equation}

\emph{Step 1: cells.}
For every large class $m$ we choose a set $Q_m \subseteq C_m$ of cells, and we let $P_m := \bigcup_{c \in Q_m} F_c$ be the set of the keys of the chosen cells.
If $|C_m| \le q$, we take $Q_m := C_m$.
Otherwise we put every cell of $C_m$ into $Q_m$ independently with probability $p_m := q/(2|C_m|)$.
We claim that, with positive probability, for all large classes $m$ and all $v \in V_0$ with $m(v) = m$,
\begin{equation}
\label{eq:step1}
  |Q_m| \le q,
  \qquad
  |P_m| \ge 2\bar u,
  \qquad
  |A_v \cap P_m| \ge \frac{\eps}{16 w}\,|P_m|.
\end{equation}
If $|C_m| \le q$, this holds with certainty.
Indeed, $P_m = W_m$ has at least $\eps|U|/(2(w+1)) \ge 2\bar u$ keys because $q \le S$, and the third inequality follows from \eqref{eq:mv} and $|P_m| \le |U|$.

Let $|C_m| > q$.
The expected size of $Q_m$ is $q/2$.
The number $|P_m|/2^{m+1}$ is a sum of independent random variables with values in $[0, 1]$, one for each cell of $C_m$, and by \eqref{eq:class} its expectation $p_m |W_m|/2^{m+1}$ is at least $q/4$.
In the same way, $|A_v \cap P_m|/2^{m+1}$ is such a sum, and by \eqref{eq:mv} and \eqref{eq:class} its expectation is
\[
  \frac{p_m\,|A_v \cap W_m|}{2^{m+1}}
  \;\ge\; \frac{q}{2|C_m|}\cdot\frac{\eps\,|U|}{2(w+1)}\cdot\frac{|C_m|}{2|U|}
  \;=\; \frac{\eps q}{8(w+1)}.
\]
By \cref{fact:chernoff} and the assumption on $q$, each of the events
\[
  |Q_m| > q,
  \qquad
  |P_m| < \tfrac{1}{2}\, p_m |W_m|,
  \qquad
  |P_m| > 2 p_m |W_m|,
  \qquad
  |A_v \cap P_m| < \tfrac{1}{2}\, p_m |A_v \cap W_m|
\]
has probability at most $\exp\bigl(-\eps q/(64(w+1))\bigr) \le e^{-4(B+w)}$; for the first three events, whose probability is at most $e^{-q/32}$, we use $\eps \le 1/2$.
There are at most $3(w+1) + 2^B \le 2^{B+w}$ such events, so with positive probability none of them occurs.
In this case
\[
  |P_m| \;\ge\; \tfrac{1}{2}\, p_m |W_m| \;\ge\; \frac{q}{4S}\cdot\frac{\eps\,|U|}{2(w+1)} \;\ge\; 4\bar u
  \qquad\text{and}\qquad
  |A_v \cap P_m| \;\ge\; \frac{p_m\,\eps\,|U|}{4(w+1)} \;\ge\; \frac{\eps}{8(w+1)}\,|P_m|,
\]
where the last step uses $|P_m| \le 2p_m|W_m| \le 2p_m|U|$.
This proves \eqref{eq:step1}.

\emph{Step 2: keys.}
Fix sets $Q_m$ with \eqref{eq:step1}.
For every large class $m$, put every key of $P_m$ into a set $P'_m$ independently with probability $\bar u/|P_m| \le 1/2$.
The expected size of $P'_m$ is $\bar u$, and for $v \in V_0$ with $m(v) = m$ the expected size of $A_v \cap P'_m$ is at least $\eps \bar u/(16 w)$ by \eqref{eq:step1}.
By \cref{fact:chernoff} and the bound on $\bar u$, each of the events
\[
  |P'_m| < \bar u/2,
  \qquad
  |P'_m| > 2\bar u,
  \qquad
  |A_v \cap P'_m| < \eps \bar u/(32 w)
\]
has probability at most $\exp\bigl(-\eps \bar u/(128 w)\bigr) \le e^{-4(B+w)}$; for the first two events, whose probability is at most $e^{-\bar u/8}$, we use $\eps \le 1/2$.
There are at most $2(w+1) + 2^B \le 2^{B+w}$ such events, so we can fix sets $P'_m$ for which none of them occurs.

Let $Q$ be the union of the sets $Q_m$, and let $U'$ be the union of the sets $P'_m$, over the large classes $m$.
There are between $1$ and $w + 1$ large classes and the sets $P'_m$ are disjoint.
So $|Q| \le (w+1)q \le c_0\, wq$ and $\bar u/2 \le |U'| \le 2(w+1)\bar u$, which gives $u/c_0 \le |U'| \le c_0\, wu$.
A key of $P'_m \subseteq P_m$ has its first cell under $v_0$ in $Q_m$, which is~(a).
For $v \in V_0$, every key $x \in A_v \cap P'_{m(v)}$ lies in $U' \cap F(v)$ and has $a(x, v) = a(x, v_0) \in Q$.
There are at least $\eps \bar u/(32 w) \ge \eps u/(c_0 w)$ such keys, which gives~(b).
\end{proof}

\subsection{Replaying snapshots without the first probe}

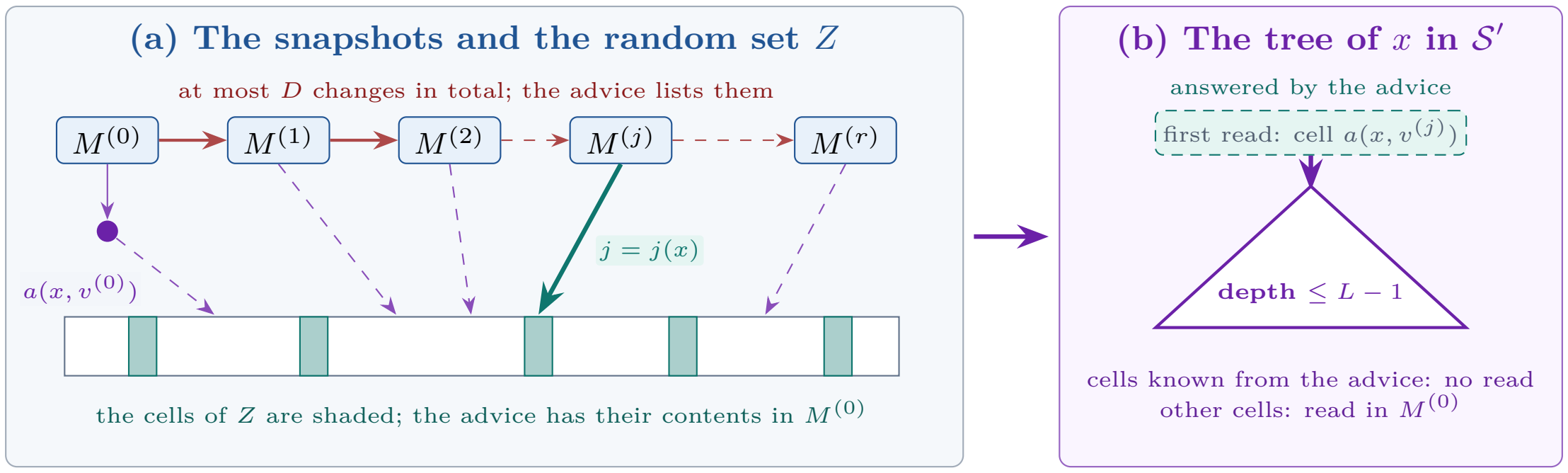
\begin{figure}[t]
\centering
\begin{tikzpicture}[x=1cm,y=1cm,font=\small,>=Stealth]
  \draw[rounded corners=3pt, fill=softgray!70, draw=neutralgray!60] (0, 0) rectangle (8.95, 4.30);
  \node[font=\footnotesize\bfseries, text=accentblue] at (4.475, 3.98) {(a) The snapshots and the random set $Z$};
  \foreach \i/\xpos/\lbl in {0/0.95/{$M^{(0)}$}, 1/2.55/{$M^{(1)}$}, 2/4.15/{$M^{(2)}$}, 3/5.75/{$M^{(j)}$}, 4/7.85/{$M^{(r)}$}} {
    \node[draw=accentblue, fill=softblue, rounded corners=2pt, font=\scriptsize, inner sep=2.5pt, minimum width=0.95cm] (m\i) at (\xpos, 3.05) {\lbl};
  }
  \draw[->, thick, accentred!80] (m0) -- (m1);
  \draw[->, thick, accentred!80] (m1) -- (m2);
  \draw[->, dashed, accentred!80] (m2) -- (m3);
  \draw[->, dashed, accentred!80] (m3) -- (m4);
  \node[font=\tiny, text=accentred!90!black] at (4.40, 3.50) {at most $D$ changes in total; the advice lists them};
  \fill[white, draw=neutralgray] (0.55, 0.85) rectangle (8.35, 1.40);
  \foreach \sx in {1.15, 2.75, 4.85, 6.20, 7.65} {
    \fill[accentteal!35, draw=accentteal] (\sx, 0.85) rectangle (\sx+0.26, 1.40);
  }
  \node[font=\tiny, text=accentteal!80!black] at (4.45, 0.50) {the cells of $Z$ are shaded; the advice has their contents in $M^{(0)}$};
  \node[circle, fill=accentpurple, inner sep=2pt] (k0) at (0.95, 2.20) {};
  \draw[->, accentpurple!80] (m0.south) -- (k0);
  \draw[->, accentpurple!80, dashed] (k0) -- (1.95, 1.42);
  \node[font=\tiny, text=accentpurple, fill=softgray!85, inner sep=0.6pt] at (0.70, 1.66) {$a(x, v^{(0)})$};
  \draw[->, accentpurple!80, dashed] (m1.south) -- (3.65, 1.42);
  \draw[->, accentpurple!80, dashed] (m2.south) -- (4.35, 1.42);
  \draw[->, very thick, accentteal] (m3.south) -- (4.98, 1.42);
  \node[font=\tiny\bfseries, text=accentteal, fill=softteal, inner sep=1pt, rounded corners=1pt] at (6.02, 2.02) {$j = j(x)$};
  \draw[->, accentpurple!80, dashed] (m4.south) -- (7.10, 1.42);
  \draw[->, very thick, accentpurple] (9.05, 2.15) -- (9.75, 2.15);
  \draw[rounded corners=3pt, fill=softpurple!45, draw=accentpurple!70] (9.85, 0) rectangle (14.55, 4.30);
  \node[font=\footnotesize\bfseries, text=accentpurple] at (12.20, 3.98) {(b) The tree of $x$ in $\Sch'$};
  \node[draw=accentteal, densely dashed, fill=softteal, rounded corners=2pt, font=\tiny, text=neutralgray!80!black, inner sep=2pt] (rt) at (12.20, 3.12) {first read: cell $a(x, v^{(j)})$};
  \node[font=\tiny, text=accentteal!90!black] at (12.20, 3.53) {answered by the advice};
  \draw[->, very thick, accentpurple] (rt.south) -- (12.20, 2.58);
  \draw[fill=white, draw=accentpurple, thick] (12.20, 2.62) -- (10.75, 1.30) -- (13.65, 1.30) -- cycle;
  \node[font=\tiny\bfseries, text=accentpurple] at (12.20, 1.62) {depth $\le L - 1$};
  \node[align=center, font=\tiny, text=accentpurple!90!black] at (12.20, 0.68) {cells known from the advice: no read\\[1pt]other cells: read in $M^{(0)}$};
\end{tikzpicture}
\caption{The replay lemma (\cref{lem:collapse}). (a)~The first cells of a typical key $x$ in the $r + 1$ snapshots are different, so a small random set $Z$ of cells contains one of them. (b)~With the contents of $Z$ and the list of changes in the advice, the tree of $x$ in the first such snapshot $j$ can be evaluated on the memory $M^{(0)}$ without its first read.}
\label{fig:collapse}
\end{figure}

The second lemma turns $r + 1$ snapshots that have almost the same memory, but few first cells in common, into one state of depth $L - 1$ (\cref{fig:collapse}).
We call this state the \emph{replayed state}.

\begin{lemma}[replay lemma]
\label{lem:collapse}
Let $r \ge 10/\rho$ be an integer and $D \ge 1$ a real number, with $S, r, D \le 2^w$.
There is a scheme $\Sch'$ of depth $L - 1$ on $U$ with density $\rho/3$ and with
\[
  B' := (r + 1)B + c_0\Bigl(\frac{S}{\rho r} + D\Bigr)w
\]
bits of advice that has the following property, where $c_0$ is the constant of \cref{lem:hitting}.
Let $X \subseteq \W$ and $\Lambda \ge 1$, and let $(M^{(j)}, v^{(j)})$, for $j = 0, \dots, r$, be states of $\Sch$ such that
\begin{enumerate}[label=\textup{(\alph*)},leftmargin=2.4em,itemsep=1pt,topsep=3pt]
  \item $\sum_{j=1}^{r} \dist(M^{(j-1)}, M^{(j)}) \le D$,
  \item $\agree(v^{(i)}, v^{(j)}) < \rho|U|/(4(r+1)^2)$ for all $i < j$, and
  \item for every $j$, the state $(M^{(j)}, v^{(j)})$ is $\Lambda$-valid for $X$.
\end{enumerate}
Then there is an advice string $v'$ of $\Sch'$ such that the state $(M^{(0)}, v')$ of $\Sch'$ is $(r+1)\Lambda$-valid for $X$.
\end{lemma}

The scheme $\Sch'$ depends only on $\Sch$, $r$ and $D$, and not on the snapshots.
The new advice has three parts, of $(r+1)B$, of about $Sw/(\rho r)$ and of about $Dw$ bits.
The first and the third favour a small $r$ and few changes, the second favours a large $r$.

\begin{proof}[Proof of \cref{lem:collapse}]
Let $p := 10/(\rho(r+1))$; then $p \le 1$.

\emph{The scheme $\Sch'$.}
An advice string of $\Sch'$ consists of
\begin{itemize}[leftmargin=2em,itemsep=1pt,topsep=3pt]
  \item a set $Z$ of at most $4pS$ cells and a word $c(z)$ for every $z \in Z$,
  \item advice strings $v_0, \dots, v_r$ of $\Sch$, and
  \item a list of at most $D$ \emph{changes}; a change is a triple $(z, j, y)$ of a cell $z$, an index $j \in \{1, \dots, r\}$ and a word $y$, and the list contains at most one change for every pair $(z, j)$.
\end{itemize}
We read the advice as a partial description of memories with the numbers $0, 1, \dots, r$.
The words $c(z)$ are the contents of the cells of $Z$ in memory~$0$, and a change $(z, j, y)$ says that the cell $z$ has the content $y$ from memory~$j$ on, until its next change.
Accordingly, for a cell $z$ and an index $j \in \{0, \dots, r\}$ we let $\mathrm{val}_j(z)$ be the word $y$ of the change $(z, i, y)$ with the largest $i \le j$.
If there is no such change and $z \in Z$, we let $\mathrm{val}_j(z) := c(z)$.
Otherwise $\mathrm{val}_j(z)$ is undefined.

A key $x \in U$ is active if $x \in F(v_j)$ and $a(x, v_j) \in Z$ for some $j$.
For an active key let $j(x)$ be the smallest such $j$.
The tree of $x$ in $\Sch'$ is obtained from the tree $R^{v_j}_x$ with $j = j(x)$: every read of a cell $z$ for which $\mathrm{val}_j(z)$ is defined is replaced by its subtree for the answer $\mathrm{val}_j(z)$.
The first read of $R^{v_j}_x$ is replaced, so the new tree has depth at most $L - 1$.
We admit only those advice strings for which at least $\rho|U|/3$ keys are active.

There are at most $2^{B'}$ advice strings.
Since $S, r, D \le 2^w$, there are at most $2^w$ choices for a cell, an index or a word, and $|Z| \le S \le 2^w$.
Hence there are at most $(S+1)\cdot 2^{2w\cdot 4pS} \le 2^{8wpS + w + 1}$ choices for $Z$ and $c$, at most $(2^B)^{r+1} = 2^{(r+1)B}$ choices for $v_0, \dots, v_r$, and at most $(D+1)\cdot 2^{3wD} \le 2^{3wD + w + 1}$ choices for the list of changes.
The product is at most $2^{B'}$, because $4pS \le 40S/(\rho r)$ and $D, w \ge 1$.

\emph{A valid state.}
Let the states $(M^{(j)}, v^{(j)})$ satisfy (a)--(c).
We choose $v'$ as follows.
Let $v_j := v^{(j)}$.
Let the list of changes consist of the triples $(z, j, M^{(j)}(z))$ with $M^{(j)}(z) \ne M^{(j-1)}(z)$; by~(a) there are at most $D$ of them.
Let $c(z) := M^{(0)}(z)$ for $z \in Z$, where $Z$ is a set that we choose below.
Then $\mathrm{val}_j(z) = M^{(j)}(z)$ whenever $\mathrm{val}_j(z)$ is defined.
When it is not defined, the cell $z$ did not change between $M^{(0)}$ and $M^{(j)}$, and $M^{(j)}(z) = M^{(0)}(z)$.
Hence, for every active key $x$, the tree of $x$ in $\Sch'$ gives on $M^{(0)}$ the answer that $R^{v^{(j)}}_x$ gives on $M^{(j)}$, where $j = j(x)$.
If $x \in X$ is active, this answer is $1$ by~(c), because $x \in F(v^{(j)})$.
If the answer is $1$ for an active key $x$, then $x$ is one of the at most $\Lambda N$ keys for which the snapshot $j(x)$ answers $1$, so this happens for at most $(r+1)\Lambda N$ keys.
Thus $(M^{(0)}, v')$ is $(r+1)\Lambda$-valid for $X$, provided that $v'$ is admitted.

\emph{The set $Z$.}
It remains to find a set $Z$ of at most $4pS$ cells for which at least $\rho|U|/3$ keys are active.
For a key $x$ let $I(x)$ be the set of the indices $j$ with $x \in F(v^{(j)})$.
Since $\sum_x |I(x)| = \sum_j |F(v^{(j)})| \ge (r+1)\rho|U|$ and $|I(x)| \le r + 1$, at least $\rho|U|/2$ keys have $|I(x)| \ge \rho(r+1)/2$.
By~(b), fewer than $\binom{r+1}{2}\cdot\rho|U|/(4(r+1)^2) < \rho|U|/8$ keys $x$ have $a(x, v^{(i)}) = a(x, v^{(j)})$ for two different indices $i, j \in I(x)$.
Call a key \emph{good} if $|I(x)| \ge \rho(r+1)/2$ and its first cells $a(x, v^{(j)})$, $j \in I(x)$, are all different.
There are more than $3\rho|U|/8$ good keys.

Put every cell into $Z$ independently with probability $p$.
A good key fails to be active with probability at most $(1-p)^{\rho(r+1)/2} \le e^{-5} < 1/100$.
By Markov's inequality, each of the following two events has probability at least $3/4$: at most $4pS$ cells are in $Z$; and fewer than $1/25$ of the good keys fail to be active.
So some set $Z$ has both properties, and for it more than $\frac{24}{25}\cdot\frac{3}{8}\,\rho|U| > \rho|U|/3$ keys are active.
\end{proof}

\section{The induction}
\label{sec:induction}

This section carries out the induction of \cref{sec:induction-overview}.
\Cref{thm:induction} says that the player loses at every depth.
The proof has three layers.
A \emph{stage} is one run of the adversary for depth $L - 1$ against the player restricted to the keys with pinned first cells; it ends with an escape or with a large cost (\cref{claim:stage}).
A \emph{chase} is a sequence of stages; it ends when the player has escaped $r$ times at small cost, and then the replay lemma applies, or when it has become too expensive (\cref{claim:chase}).
The \emph{replayed player} answers a second adversary for depth $L - 1$ with the states that the completed chases produce (\cref{sec:replayed}).
\Cref{sec:bookkeeping} only compares exponents.

\subsection{The statement}

Let $A_0 := 4$ and $A_L := 40 A_{L-1}^2$ for $L \ge 1$.
Then $40 A_L = (40 A_{L-1})^2$, so
\[
  A_L = \tfrac{1}{40}\cdot 160^{2^L} = 2^{O(2^L)}.
\]

\begin{theorem}[the player loses]
\label{thm:induction}
There is an absolute constant $\beta_0$ for which the following holds.
Let $L \ge 0$ and $s \ge 1$ be integers, let $T \ge 1$ be a real number, and let $\beta \ge \max(\beta_0, w, C, 21^L T)$ be an integer.
Let $\Sch$ be a scheme of depth $L$ on $U$ with $B$ bits of advice and density $\rho$, let $\Lambda \ge 1$, and let $X_0$ and $N'$ be as in the game.
Assume that
\begin{enumerate}[label=\textup{(H\arabic*)},leftmargin=3em,itemsep=1pt,topsep=3pt]
  \item $\rho \ge \beta^{-s}$ and $N' \ge N/\beta^{s}$,
  \item $B \le N/\beta^{A_L s}$, and
  \item $N \ge \beta^{2 A_L s}$ and $|U| \ge \beta^{2 A_L s}\,\Lambda N$.
\end{enumerate}
Then no player for $(\Sch, X_0, N')$ survives all histories with at most $\beta^{A_L s}$ batches.
\end{theorem}

Recall that a player fails to survive a history if one of its states is not $\Lambda$-valid or if its cost exceeds $T N'$.
All quantities of the theorem are measured in powers of one number $\beta$.
We call the integer $s$ the \emph{slack}: it says how far the density and the number of insertions are from their largest possible values.
Hypothesis (H2) says that the advice is short, and (H3) says that there is room: $N$ is large, and $U$ has many more keys than a valid state may answer with $1$.
The cost bound $T$ may be as large as $\beta/21^L$.
To get a strong lower bound one therefore takes $\beta$ as large as (H3) allows, which is $\beta \approx \min(N, 2^w/N)^{1/(2A_L)}$ when $s = 1$, $\Lambda = 1$ and $U = \W$.

For $L = 0$ the theorem is \cref{lem:base}.
Indeed, $A_0 = 4$, so (H1) and (H2) give $B \le N/\beta^{4s} \le \rho N'$, and (H1) and (H3) give $\rho|U| \ge \beta^{7s}\Lambda N \ge 8\Lambda N$.
The lemma yields a history with one batch that no player survives.

\subsection{The induction step: set-up}

Let $L \ge 1$, write $A := A_{L-1}$, and assume that the theorem holds for depth $L - 1$.
Let $\Sch$, $\beta$, $s$, $T$, $\Lambda$, $X_0$ and $N'$ satisfy the hypotheses for depth $L$, and put $K := \beta^{A_L s} = \beta^{40 A^2 s}$.
Call a history \emph{short} if it has at most $K$ batches.
Suppose, for a contradiction, that some player $\Pl$ survives every short history.

\Cref{tab:parameters} lists the parameters of the proof; $c_0$ is the constant of \cref{lem:hitting,lem:collapse}.
We fix, for every advice string $v \in V$, a set $Q_v$ of cells and a set $U_v \subseteq F(v)$ of keys as in \cref{lem:hitting}, applied with $v_0 := v$ and with the $\eps$ and $q$ of the table \textup{(N1)}.
We say that an advice string $v$ \emph{follows} $v'$ if $\agree(v, v') \ge \eps|U|$.
Every advice string follows itself, since $\agree(v, v) = |F(v)| \ge \rho|U|$.
In the terms of \cref{sec:remedy}, the player escapes when its advice follows the advice of no snapshot.

All constructions below make choices: a history provided by the induction hypothesis, an advice string provided by \cref{lem:collapse}.
We assume that every choice is made by a fixed rule, so that the constructed objects are functions of the histories.
The proof also uses a number of inequalities between the parameters.
We mark them (N1)--(N5) where they are used and verify them together in \cref{sec:bookkeeping}.

\begin{table}[t]
\centering
\caption{The parameters of the induction step. Here $A = A_{L-1}$, so that $A_L = 40A^2$, and $c_0$ is the constant of \cref{lem:hitting,lem:collapse}.}
\label{tab:parameters}
\vspace{0.3em}
{\small
\begin{tabular}{@{}lll@{}}
\toprule
Parameter & Value & Role \\
\midrule
$r$ & $\beta^{4As}$ & number of escapes in a completed chase \\
$\eps$ & $\rho/(4(r+1)^2)$ & threshold for ``follows'', as in \cref{lem:collapse}(b) \\
$n$ & $\lfloor N/\beta^{8As} \rfloor$ & number of keys that a stage may insert \\
$D$ & $20\,T r n$ & cost at which a chase is abandoned \\
$q$ & $\lfloor N/\beta^{22A^2 s} \rfloor$ & number of pinned cells per snapshot, up to the factor $c_0 w$ \\
$u$ & $\eps q |U|/(S w)$ & number of pinned keys per snapshot, up to factors $c_0$ and $w$ \\
\midrule
slack, cost bound & $20As$,\; $21\,T$ & in the inner use of depth $L - 1$ (\cref{claim:stage}) \\
slack, cost bound & $s + 1$,\; $4\,T$ & in the outer use of depth $L - 1$ (\cref{sec:replayed}) \\
\bottomrule
\end{tabular}}
\end{table}

\subsection{Stages and chases}

\paragraph{A stage.}
A stage starts from a short history $H$ and a list $v^{(0)}, \dots, v^{(\ell-1)}$ of advice strings, $1 \le \ell \le r$, such that $v_H$ follows a member of the list.
The list holds the advice strings of the snapshots taken so far.
We assume that there is \emph{room}: $H$ has at most $N' - n$ keys and at most $K - \beta^{20A^2 s}$ batches.

\begin{claim}[one stage]
\label{claim:stage}
There is a history $H^+$ that extends $H$ by at most $n$ keys and at most $\beta^{20A^2 s}$ batches such that
\begin{itemize}[leftmargin=3em,itemsep=1pt,topsep=3pt]
  \item[\textup{(A)}] $v_{H^+}$ follows no member of the list, or
  \item[\textup{(B)}] $v_{H^+}$ follows a member of the list, and $\cost(H^+) - \cost(H) > 21\,T n$.
\end{itemize}
\end{claim}

In case~(A) the player has escaped.
In case~(B) it has stayed and paid.

\begin{claimproof}
\emph{The pinned scheme.}
Let $Q$ be the union of the sets $Q_{v^{(i)}}$ and let $U^\circ$ be the union of the sets $U_{v^{(i)}}$, over the members of the list.
By \cref{lem:hitting},
\begin{equation}
\label{eq:pinned-sizes}
  |Q| \le c_0\, wqr
  \qquad\text{and}\qquad
  u/c_0 \le |U^\circ| \le c_0\, wur.
\end{equation}
We define a scheme $\Sch^\circ$ of depth $L - 1$ on $U^\circ$.
Its advice strings are the pairs $(v, c)$ of an advice string $v \in V$ that follows a member of the list and an assignment $c$ of a word to every cell of $Q$.
The active keys for $(v, c)$ are the keys $x \in U^\circ \cap F(v)$ with $a(x, v) \in Q$.
The tree of such a key is $R^v_x$ in which every read of a cell $z \in Q$ is replaced by its subtree for the answer $c(z)$.
The first read is replaced, so the depth is at most $L - 1$.
The scheme has $B^\circ := B + w|Q|$ bits of advice.
If $v$ follows the member $v^{(i)}$ of the list, then by \cref{lem:hitting}(b) at least $\eps u/(c_0 w)$ keys of $U_{v^{(i)}} \cap F(v)$ have their first cell under $v$ in $Q_{v^{(i)}} \subseteq Q$.
By \eqref{eq:pinned-sizes}, the density of $\Sch^\circ$ is therefore at least
\[
  \rho^\circ := \frac{\eps u/(c_0 w)}{c_0\, wur} = \frac{\eps}{c_0^2\, w^2 r}.
\]
Let $M$ be a memory and let $v$ follow a member of the list.
Then $(M, (v, M|_Q))$ is a state of $\Sch^\circ$, where $M|_Q$ denotes the contents of the cells of $Q$ in $M$, and it gives the same answers as the state $(M, v)$ of $\Sch$ on its active keys.
Consequently,
\begin{equation}
\label{eq:pinned-valid}
  \text{if $(M, v)$ is $\Lambda$-valid for a set $X$ in $\Sch$, then $(M, (v, M|_Q))$ is $\Lambda$-valid for $X$ in $\Sch^\circ$.}
\end{equation}

\emph{The pinned player.}
We define a player $\Pl^\circ$ for $(\Sch^\circ, X_H, n)$.
A history $H^\circ$ of this game consists of batches of keys of $U^\circ$ outside $X_H$ with at most $n$ keys in total.
Since there is room, the concatenation $H H^\circ$ is a history of $\Pl$.
Call $H^\circ$ \emph{calm} if $v_{HH''}$ follows a member of the list for every prefix $H''$ of $H^\circ$.
The empty history is calm.
For a calm history $H^\circ$, the state of $\Pl^\circ$ is $(M, (v, M|_Q))$, where $(M, v)$ is the state of $\Pl$ after $HH^\circ$, and its cost is the cost $c_{HH^\circ}$ of $\Pl$.
For a history that is not calm, $\Pl^\circ$ takes the state of the longest calm prefix and the cost $0$.
In other words, $\Pl^\circ$ copies $\Pl$ until the first escape and stands still from then on.
Its costs cover the changes of its memory, so it is a player.

\emph{The inner use.}
We apply the theorem for depth $L - 1$ to $\Sch^\circ$ and $\Pl^\circ$, with the slack $20As$ and the cost bound $21\,T$ \textup{(N2)}.
It gives a history $H^\circ$ with at most $\beta^{A \cdot 20As}$ batches that $\Pl^\circ$ does not survive.
If $H^\circ$ is not calm, let $H^+$ be $H$ followed by the shortest prefix of $H^\circ$ that is not calm; this is case~(A).
If $H^\circ$ is calm, let $H^+ := HH^\circ$.
Since there is room, $HH''$ is a short history for every prefix $H''$ of $H^\circ$.
The player $\Pl$ survives it, so its state after $HH''$ is $\Lambda$-valid for $X_{HH''}$, and by \eqref{eq:pinned-valid} so is the state of $\Pl^\circ$ after $H''$.
Since $\Pl^\circ$ does not survive $H^\circ$, its cost on $H^\circ$ exceeds $21\,Tn$.
This cost is $\cost(HH^\circ) - \cost(H)$, and we are in case~(B).
\end{claimproof}

\paragraph{A chase.}
A chase starts from a short history $G$.
Its list is at first $(v_G)$, and its current history is $G$.
The chase performs stages.
Each stage replaces the current history $H$ by the history $H^+$ of \cref{claim:stage}, and in case~(A) it appends $v_{H^+}$ to the list.
In both cases the advice of the new current history follows a member of the list, as the next stage requires.
After each stage we check two conditions, in this order.
If the cost of the chase, $\cost(H) - \cost(G)$, exceeds $D$, the chase is \emph{abandoned}.
Otherwise, if the list has $r + 1$ members, the chase is \emph{completed}.
In both cases the chase ends at the current history.

\begin{claim}[one chase]
\label{claim:chase}
Consider a chase that starts from $G$, and suppose that there was room before each of its stages so far.
\begin{enumerate}[label=\textup{(\roman*)},leftmargin=2.4em,itemsep=1pt,topsep=3pt]
  \item If the chase has not ended, it has performed at most $2r - 2$ stages. In particular, a chase ends after at most $2r - 1$ stages.
  \item If the chase is completed, there is an advice string $v'$ of the scheme $\Sch'$ of \cref{lem:collapse}, for the $r$ and $D$ of \cref{tab:parameters}, such that the state $(M_G, v')$ of $\Sch'$ is $(r+1)\Lambda$-valid for $X_G$.
\end{enumerate}
\end{claim}

\begin{claimproof}
(i) Suppose that the chase has not ended.
Then its cost is at most $D = 20\,Trn$.
Every stage of type~(B) adds more than $21\,Tn$ to the cost, so there were fewer than $r$ of them.
The list has at most $r$ members, so there were at most $r - 1$ stages of type~(A).

(ii) Let $H^{(0)} := G$, and for $j = 1, \dots, r$ let $H^{(j)}$ be the current history after the $j$th stage of type~(A).
Let $(M^{(j)}, v^{(j)})$ be the state of $\Pl$ after $H^{(j)}$; these states are the snapshots.
We check the hypotheses of \cref{lem:collapse} \textup{(N3)} for $X := X_G$.
(a)~The costs of $\Pl$ cover the changes of its memory, so by the triangle inequality $\sum_j \dist(M^{(j-1)}, M^{(j)})$ is at most the cost of the chase, which is at most $D$.
(b)~The advice $v^{(j)}$ follows no earlier member of the list, so $\agree(v^{(i)}, v^{(j)}) < \eps|U| = \rho|U|/(4(r+1)^2)$ for $i < j$.
(c)~The history $H^{(j)}$ is short, so $\Pl$ survives it, and $(M^{(j)}, v^{(j)})$ is $\Lambda$-valid for $X_{H^{(j)}}$, hence also for its subset $X_G$ by \cref{obs:monotone}.
The lemma gives $v'$.
\end{claimproof}

\subsection{The replayed player and the contradiction}
\label{sec:replayed}

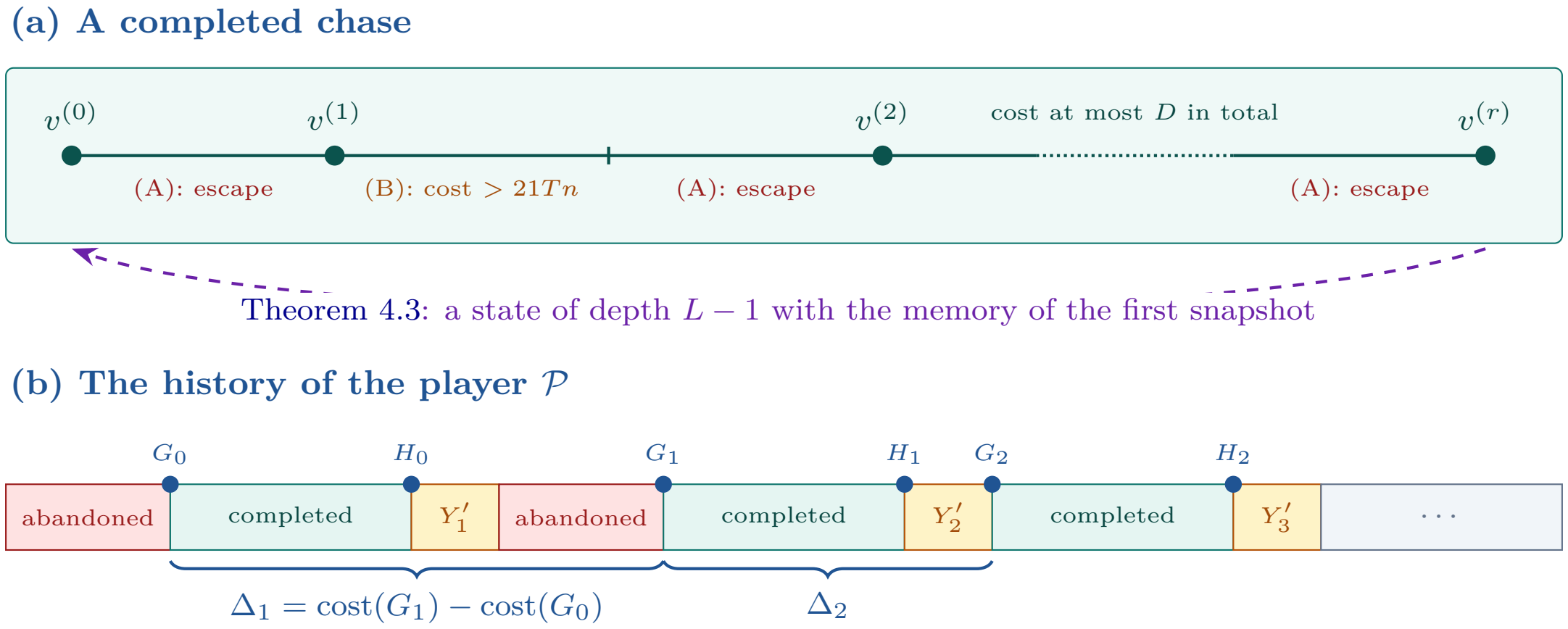
\begin{figure}[t]
\centering
\begin{tikzpicture}[x=1cm,y=1cm,font=\small,>=Stealth]
  \node[anchor=west, font=\footnotesize\bfseries, text=accentblue] at (0.1, 5.55) {(a) A completed chase};
  \fill[softteal!60, draw=accentteal, rounded corners=2pt] (0.2, 3.55) rectangle (14.4, 5.15);
  \draw[thick, accentteal!70!black] (0.8, 4.35) -- (9.6, 4.35);
  \draw[thick, accentteal!70!black, densely dotted] (9.6, 4.35) -- (11.4, 4.35);
  \draw[thick, accentteal!70!black] (11.4, 4.35) -- (13.7, 4.35);
  \foreach \x/\lbl in {0.8/{$v^{(0)}$}, 3.2/{$v^{(1)}$}, 8.2/{$v^{(2)}$}, 13.7/{$v^{(r)}$}} {
    \fill[accentteal!70!black] (\x, 4.35) circle (2.6pt);
    \node[above, font=\scriptsize, text=accentteal!60!black] at (\x, 4.45) {\lbl};
  }
  \draw[thick, accentteal!70!black] (5.7, 4.27) -- (5.7, 4.43);
  \node[below, font=\tiny, text=accentred] at (2.0, 4.28) {(A): escape};
  \node[below, font=\tiny, text=accentamber!90!black] at (4.45, 4.28) {(B): cost $> 21Tn$};
  \node[below, font=\tiny, text=accentred] at (6.95, 4.28) {(A): escape};
  \node[below, font=\tiny, text=accentred] at (12.55, 4.28) {(A): escape};
  \node[font=\tiny, text=accentteal!60!black] at (10.5, 4.75) {cost at most $D$ in total};
  \draw[->, thick, dashed, accentpurple] (13.7, 3.50) .. controls (11.5, 2.75) and (3.0, 2.75) .. (0.8, 3.50);
  \node[fill=white, inner sep=1.5pt, font=\scriptsize, text=accentpurple] at (7.25, 2.92)
    {\cref{lem:collapse}: a state of depth $L - 1$ with the memory of the first snapshot};
  \node[anchor=west, font=\footnotesize\bfseries, text=accentblue] at (0.1, 2.25) {(b) The history of the player $\Pl$};
  \fill[softred, draw=accentred] (0.2, 0.75) rectangle (1.7, 1.35);
  \node[font=\tiny, text=accentred] at (0.95, 1.05) {abandoned};
  \fill[softteal, draw=accentteal] (1.7, 0.75) rectangle (3.9, 1.35);
  \node[font=\tiny, text=accentteal!60!black] at (2.8, 1.05) {completed};
  \fill[softamber, draw=accentamber] (3.9, 0.75) rectangle (4.7, 1.35);
  \node[font=\tiny, text=accentamber!90!black] at (4.3, 1.05) {$Y'_1$};
  \fill[softred, draw=accentred] (4.7, 0.75) rectangle (6.2, 1.35);
  \node[font=\tiny, text=accentred] at (5.45, 1.05) {abandoned};
  \fill[softteal, draw=accentteal] (6.2, 0.75) rectangle (8.4, 1.35);
  \node[font=\tiny, text=accentteal!60!black] at (7.3, 1.05) {completed};
  \fill[softamber, draw=accentamber] (8.4, 0.75) rectangle (9.2, 1.35);
  \node[font=\tiny, text=accentamber!90!black] at (8.8, 1.05) {$Y'_2$};
  \fill[softteal, draw=accentteal] (9.2, 0.75) rectangle (11.4, 1.35);
  \node[font=\tiny, text=accentteal!60!black] at (10.3, 1.05) {completed};
  \fill[softamber, draw=accentamber] (11.4, 0.75) rectangle (12.2, 1.35);
  \node[font=\tiny, text=accentamber!90!black] at (11.8, 1.05) {$Y'_3$};
  \fill[softgray, draw=neutralgray] (12.2, 0.75) rectangle (14.4, 1.35);
  \node[font=\scriptsize, text=neutralgray] at (13.3, 1.05) {$\cdots$};
  \foreach \x/\lbl in {1.7/{$G_0$}, 3.9/{$H_0$}, 6.2/{$G_1$}, 8.4/{$H_1$}, 9.2/{$G_2$}, 11.4/{$H_2$}} {
    \fill[accentblue] (\x, 1.35) circle (2.2pt);
    \node[above, font=\tiny, text=accentblue] at (\x, 1.40) {\lbl};
  }
  \draw[decorate, decoration={brace, amplitude=4pt, mirror, raise=2pt}, thick, accentblue]
    (1.7, 0.72) -- (6.2, 0.72) node[midway, below=6pt, font=\scriptsize, text=accentblue] {$\Delta_1 = \cost(G_1) - \cost(G_0)$};
  \draw[decorate, decoration={brace, amplitude=4pt, mirror, raise=2pt}, thick, accentblue]
    (6.2, 0.72) -- (9.2, 0.72) node[midway, below=6pt, font=\scriptsize, text=accentblue] {$\Delta_2$};
\end{tikzpicture}
\caption{(a)~A chase consists of stages. A stage of type~(A) ends with an escape and a new snapshot; a stage of type~(B) costs the player more than $21\,Tn$. A chase with $r$ escapes and cost at most $D$ is completed, and \cref{lem:collapse} turns its snapshots into one state of depth $L - 1$. (b)~The history of $\Pl$ consists of chases and of the batches $Y'_i$ of the outer adversary. The replayed player $\Pl'$ answers the $i$th batch with the state obtained from the first completed chase after it, which started at the history $G_i$ and ended at $H_i$.}
\label{fig:timeline}
\end{figure}

Let $\Sch'$ be the scheme of \cref{lem:collapse} for the $r$ and $D$ of \cref{tab:parameters}.
It has depth $L - 1$.
We define a player $\Pl'$ for $(\Sch', X_0, N_{\mathrm{out}})$, where $N_{\mathrm{out}} := \lfloor N'/2 \rfloor$, and we let $K_{\mathrm{out}} := \beta^{A(s+1)}$.

Let $(Y'_1, \dots, Y'_k)$ be a history of the new game: the batches $Y'_i$ are disjoint sets of keys of $U$ outside $X_0$ with at most $N_{\mathrm{out}}$ keys in total.
We build histories $G_0, H_0, G_1, H_1, \dots$ of the player $\Pl$ (\cref{fig:timeline}).
\begin{itemize}[leftmargin=2em,itemsep=2pt,topsep=3pt]
  \item Start chases from the empty history, each from the history at which the previous one ended, until a chase is completed.
  Let $G_0$ be the history from which the completed chase started, and $H_0$ the history at which it ended.
  \item For $i = 1, \dots, \min(k, K_{\mathrm{out}})$: remove from $Y'_i$ the keys that are in $X_{H_{i-1}}$; if keys remain, append them to $H_{i-1}$ as a batch.
  From the resulting history start chases as before, until a chase is completed.
  Let $G_i$ be the history from which the completed chase started, and $H_i$ the history at which it ended.
\end{itemize}
By \cref{claim:chase}(ii) there is an advice string $v'_i$ such that $(M_{G_i}, v'_i)$ is $(r+1)\Lambda$-valid for $X_{G_i}$ in $\Sch'$.
For $k \le K_{\mathrm{out}}$, the state of $\Pl'$ after $(Y'_1, \dots, Y'_k)$ is the replayed state $(M_{G_k}, v'_k)$, and for $k \ge 1$ its cost is
\[
  \Delta_k := \cost(G_k) - \cost(G_{k-1}).
\]
For $k > K_{\mathrm{out}}$, the player $\Pl'$ keeps the state that it has after the first $K_{\mathrm{out}}$ batches, at cost $0$.

\begin{claim}[room]
\label{claim:room}
In the construction of $G_0, H_0, \dots, G_k, H_k$ for $k \le K_{\mathrm{out}}$, there is room before every stage, fewer than $N'/(20rn)$ chases are abandoned, and all histories that occur are short histories of $\Pl$.
\end{claim}

\begin{claimproof}
We go through the stages of the construction in order.
Consider the beginning of a stage, and assume that there was room before every earlier stage.
Then all earlier histories are short.
Every chase so far, including the one in progress, has had fewer than $2r$ stages by \cref{claim:chase}(i), and every stage has added at most $n$ keys and at most $\beta^{20A^2s}$ batches.
Let $f$ be the number of chases that have been abandoned.
The history at which the last of them ended is short, so $\Pl$ survives it and its cost is at most $TN'$.
The abandoned chases are disjoint parts of this history and each has cost more than $D = 20\,Trn$.
Hence $f < N'/(20rn)$.
At most $K_{\mathrm{out}}$ chases have been completed, and one chase is in progress.
Together with the batches $Y'_i$, which contain at most $N'/2$ keys, the current history has at most
\[
  \frac{N'}{2} + \Bigl(\frac{N'}{20rn} + K_{\mathrm{out}} + 1\Bigr)\cdot 2rn \;\le\; N' - n
\]
keys and at most
\[
  K_{\mathrm{out}} + \Bigl(\frac{N'}{20rn} + K_{\mathrm{out}} + 1\Bigr)\cdot 2r\,\beta^{20A^2s} \;\le\; K - \beta^{20A^2s}
\]
batches \textup{(N5)}.
So the current history is a short history of $\Pl$, there is room before the stage, and the history after the stage is short.
This applies in particular to the first stage after the keys of a batch $Y'_i$ have been appended.
Since fewer than $N'/(20rn)$ chases are abandoned, each of the histories $G_i$ and $H_i$ is reached.
\end{claimproof}

\begin{proof}[Proof of \cref{thm:induction}]
The case $L = 0$ was treated above.
For $L \ge 1$ we continue with the set-up and show that $\Pl'$ survives every history with at most $K_{\mathrm{out}}$ batches.
This contradicts the theorem for depth $L - 1$, applied to $\Sch'$ and $\Pl'$ with the slack $s + 1$, the cost bound $4\,T$ and $(r+1)\Lambda$ in place of $\Lambda$ \textup{(N4)}.

Let $(Y'_1, \dots, Y'_k)$ be a history of $\Pl'$ with $k \le K_{\mathrm{out}}$.
First, $\Pl'$ is a player: the history $G_{i-1}$ is a prefix of $G_i$, and the costs of $\Pl$ cover the changes of its memory, so $\Delta_i \ge \dist(M_{G_{i-1}}, M_{G_i})$ by the triangle inequality.
Second, its states are valid.
The set $X_{G_i}$ contains $X_0$ and the batches $Y'_1, \dots, Y'_i$, because the keys of $Y'_i$ are either in $X_{H_{i-1}}$ or are appended to $H_{i-1}$.
The state $(M_{G_i}, v'_i)$ is $(r+1)\Lambda$-valid for $X_{G_i}$, hence by \cref{obs:monotone} also for $X_0 \cup Y'_1 \cup \dots \cup Y'_i$.
Third, its cost is small.
The history $H_k$ is short by \cref{claim:room}, so $\Pl$ survives it, and
\[
  \sum_{i=1}^{k} \Delta_i \;=\; \cost(G_k) - \cost(G_0) \;\le\; \cost(H_k) \;\le\; T N' \;\le\; 4\,T N_{\mathrm{out}},
\]
where the last step uses $N' \ge 2$.
So $\Pl'$ survives $(Y'_1, \dots, Y'_k)$.
\end{proof}

\subsection{Bookkeeping}
\label{sec:bookkeeping}

This subsection verifies the inequalities (N1)--(N5).
It contains no ideas and can be skipped.
Every inequality compares powers of $\beta$, and we use the following facts without mention: $w, C, T \le \beta$; $A \ge 4$ and $s \ge 1$; $r + 1 \le 2r$; and $\beta \ge \beta_0$, where we take $\beta_0 := c_0^3$.
So a constant factor of at most $c_0^3$ is absorbed by one factor $\beta$.
By (H3), $N \ge \beta^{80A^2s}$.
So the rounding in the definitions of $n$, $q$ and $N_{\mathrm{out}}$ loses at most a factor $2$, and $w \le \beta \le N/\beta^{40A^2s}$, which gives $B + w \le 2N/\beta^{40A^2s}$ by (H2).
Also $2^w \ge |U| \ge \beta^{80A^2s}\Lambda N$ by (H3).

\paragraph{(N1) The hypotheses of \cref{lem:hitting}.}
Clearly $1 \le q \le N \le S$ and $\eps \le \rho/2$.
Since $1/\eps \le 16r^2/\rho \le 16\beta^{8As + s}$,
\[
  \frac{c_0\, w(B+w)}{\eps} \;\le\; 32 c_0\,\beta^{\,1 + 8As + s - 40A^2s}\,N \;\le\; \frac{N}{2\beta^{22A^2s}} \;\le\; q,
\]
because $18A^2s \ge 8As + s + 3$.
For $u$ we use (H3):
\begin{equation}
\label{eq:u-large}
  u \;=\; \frac{\eps q\,|U|}{Sw} \;\ge\; \frac{\beta^{-s}}{16\beta^{8As}}\cdot\frac{N}{2\beta^{22A^2s}}\cdot\frac{\beta^{80A^2s}\Lambda N}{\beta^2 N} \;\ge\; \beta^{50A^2s}\Lambda N,
\end{equation}
because $8A^2s \ge 8As + s + 3$.
In particular $u \ge N \ge q \ge c_0\, w(B+w)/\eps$.

\paragraph{(N2) The inner use.}
We check the hypotheses of the theorem for depth $L - 1$, the scheme $\Sch^\circ$ on $U^\circ$, the slack $s^\circ := 20As$ and the cost bound $21\,T$.
First, $\beta \ge 21^{L-1}\cdot 21\,T$.
Since there is room, $|X_H| + n \le |X_0| + N' \le N$, and $n \ge 1$.
For (H1),
\[
  \rho^\circ \;=\; \frac{\eps}{c_0^2\,w^2 r} \;\ge\; \frac{\rho}{16 c_0^2\, r^3 w^2} \;\ge\; \beta^{-(s + 12As + 3)} \;\ge\; \beta^{-20As}
  \qquad\text{and}\qquad
  n \;\ge\; \frac{N}{2\beta^{8As}} \;\ge\; \frac{N}{\beta^{20As}}.
\]
For (H2), by \eqref{eq:pinned-sizes},
\[
  B^\circ \;\le\; B + c_0\, w^2 q r \;\le\; \frac{N}{\beta^{40A^2s}} + \frac{c_0\,\beta^{2 + 4As}\,N}{\beta^{22A^2s}} \;\le\; \frac{N}{\beta^{20A^2s}} \;=\; \frac{N}{\beta^{A s^\circ}},
\]
because $2A^2s \ge 4As + 3$.
For (H3), $N \ge \beta^{40A^2s} = \beta^{2As^\circ}$, and $|U^\circ| \ge u/c_0 \ge \beta^{40A^2s}\Lambda N$ by \eqref{eq:pinned-sizes} and \eqref{eq:u-large}.

\paragraph{(N3) The hypotheses of \cref{lem:collapse}.}
We have $r = \beta^{4As} \ge 10\beta^{s} \ge 10/\rho$.
Further, $S = CN \le \beta N \le 2^w$, $r \le N \le 2^w$, and $1 \le D = 20\,Trn \le 20\beta^{1 + 4As - 8As}N \le N$.

\paragraph{(N4) The outer use.}
We check the hypotheses of the theorem for depth $L - 1$, the scheme $\Sch'$ on $U$, the slack $s + 1$, the cost bound $4\,T$ and $\Lambda' := (r+1)\Lambda$.
First, $\beta \ge 21^{L-1}\cdot 4\,T$, and $|X_0| + N_{\mathrm{out}} \le N$ with $N_{\mathrm{out}} \ge 1$.
For (H1), the density of $\Sch'$ is $\rho/3 \ge \beta^{-(s+1)}$, and $N_{\mathrm{out}} \ge N'/3 \ge N/\beta^{s+1}$.
For (H2) we bound the three parts of $B' = (r+1)B + c_0 Sw/(\rho r) + c_0 Dw$ separately.
Each is at most a third of $N/\beta^{A(s+1)}$:
\[
  (r+1)B \le 2\beta^{4As - 40A^2s}\,N,
  \qquad
  \frac{c_0\, Sw}{\rho r} \le c_0\,\beta^{s + 2 - 4As}\,N,
  \qquad
  c_0\, Dw \le 20 c_0\,\beta^{2 - 4As}\,N,
\]
and the exponents satisfy $40A^2s - 4As \ge A(s+1) + 1$ and $4As - s - 2 \ge A(s+1) + 1$.
For (H3), $N \ge \beta^{2A(s+1)}$, and $|U| \ge \beta^{80A^2s}\Lambda N \ge \beta^{2A(s+1)}\cdot 2r\Lambda N \ge \beta^{2A(s+1)}\Lambda' N$.

\paragraph{(N5) Room.}
By (H1), $N' \ge N/\beta^s \ge \beta^{79A^2s}$, and $n \le N/\beta^{8As} \le N'/10$.
The number of chases is at most $N'/(20rn) + K_{\mathrm{out}} + 1$.
For the keys,
\[
  \frac{N'}{20rn}\cdot 2rn = \frac{N'}{10}
  \qquad\text{and}\qquad
  (K_{\mathrm{out}} + 1)\cdot 2rn \;\le\; 4\beta^{A(s+1) + 4As - 8As}\,N \;\le\; \frac{N}{10\beta^{s}} \;\le\; \frac{N'}{10},
\]
because $3As \ge A + s + 2$.
So the number of keys is at most $N'/2 + N'/10 + N'/10 \le N' - n$.
For the batches, $N'/(20rn) \le N/(20rn) \le \beta^{4As}$ and $K_{\mathrm{out}} + 1 \le \beta^{4As}$, so the number of chases is at most $2\beta^{4As}$ and the number of batches is at most
\[
  \beta^{A(s+1)} + 2\beta^{4As}\cdot 2\beta^{4As}\cdot\beta^{20A^2s} \;\le\; \beta^{20A^2s + 8As + 1} \;\le\; \beta^{40A^2s} - \beta^{20A^2s} \;=\; K - \beta^{20A^2s}.
\]

\section{Lower bounds for data structures}
\label{sec:proofs}

We return from the game to data structures and prove the theorems of the introduction.
Recall that $\Nhat = \min(N, 2^w/N)$, that $\Phi = \log_w \Nhat$ is the headroom, that $A_d = \frac{1}{40}\cdot 160^{2^d}$, and that $\beta_0$ is the constant of \cref{thm:induction}.

\subsection{The trade-off}

\begin{theorem}[trade-off, general form]
\label{thm:general}
Let $d \ge 1$ be an integer, and let $\beta \ge \max(\beta_0, w, C)$ be an integer with $\beta^{2A_d} \le \Nhat$.
Consider a structure with $S = CN$ cells.
\begin{enumerate}[label=\textup{(\alph*)},leftmargin=2.4em,itemsep=3pt,topsep=3pt]
  \item \emph{Worst-case lookups.}
  Suppose that after every sequence of at most $N$ insertions every lookup answers correctly and makes at most $d$ probes.
  If $\beta \ge 21^d$, then during some sequence of at most $N$ insertions the structure changes cells more than $(\beta/21^d)\,N$ times in total.
  \item \emph{Amortized lookups.}
  Let $\tins \ge 0$ and $\tlook \ge 0$ be real numbers with $\lfloor 2\tlook \rfloor + 1 = d$.
  Suppose that the structure is correct on every sequence of $m \in [N, 2N]$ operations and makes at most $\tins \mins + \tlook \mlook$ probes on it, where $\mins$ is the number of insertions and $\mlook$ the number of lookups of the sequence.
  Then
  \[
    \tins \;>\; \frac{\beta}{2(d+1)\,21^d} - 2.
  \]
\end{enumerate}
\end{theorem}

Part~(a) charges an insertion only for the cells that it changes, and it allows lookups to write.
Part~(b) counts all probes and lets the lookups be fast only on average.
In both parts the best choice is $\beta = \lfloor \Nhat^{1/(2A_d)} \rfloor$.
This choice satisfies $\beta \ge w$ exactly when the headroom $\Phi$ is at least $2A_d$, and this is how $\Phi$ enters.
For constant $d$ and large $\Phi$, an insertion then costs $\Nhat^{\,2^{-O(2^d)}}$.

\begin{proof}[Proof of \cref{thm:general}\textup{(a)}]
Let $\Sch$ and the player be as in \cref{lem:structure-player}.
We apply \cref{thm:induction} with $L := d$, $s := 1$, $T := \beta/21^d$, $\Lambda := 1$, $X_0 := \emptyset$ and $N' := N$.
The scheme has $U = \W$, $B = 0$ and $\rho = 1$.
Hypotheses (H1) and (H2) are clear, and (H3) holds because $\beta^{2A_d} \le N$ and $\beta^{2A_d} N \le 2^w$.
So the player does not survive some history $H$.
Its states are $1$-valid, so $\cost(H) > TN$, and \cref{lem:structure-player} gives the sequence of insertions.
\end{proof}

For part~(b) we first make the lookups fast in the worst case.
The player performs extra lookups until the memory is in a state in which every lookup is fast.
This is the only place where it matters that lookups may change the memory.

\begin{lemma}[cleaning]
\label{lem:clean}
Let $\tins$, $\tlook$ and $d$ be as in \cref{thm:general}\textup{(b)}, let $k := \lceil \tins \rceil + 1$ and $N' := \lfloor (N-1)/k \rfloor$, and assume that $N > 2k + 2$.
Let $\D$ be a structure that satisfies the hypothesis of \cref{thm:general}\textup{(b)}, and let $\Sch$ be the scheme of \cref{lem:structure-player}.
Then there is a player for $(\Sch, \emptyset, N')$ such that, for every history $H$, its state is $1$-valid for $X_H$ and $\cost(H) \le 2(d+1)k\,N'$.
\end{lemma}

\begin{proof}
Call a memory \emph{clean} if every lookup makes at most $d$ probes on it.
To \emph{clean} the memory means to repeat the following step until the memory is clean: perform the lookup of the smallest key whose lookup makes more than $d$ probes.

The player is defined as follows.
Clean the initial memory.
For every batch of the history, insert its keys in increasing order and then clean the memory.
Let $M_H$ be the memory at the end, and let $c_H$ be the number of probes of the insertions of the last batch and of the cleaning lookups after them.
A cell that changes is written by a probe, so $c_H \ge \dist(M_{H^-}, M_H)$.

Fewer than $N$ cleaning lookups are performed in total; in particular, every cleaning ends.
Suppose not, and consider the sequence of all operations up to the $N$th cleaning lookup.
It has $\mins \le N'$ insertions and $\mlook = N$ lookups, so its length is in $[N, 2N]$.
Every cleaning lookup makes at least $d + 1$ probes, so the structure makes at least $(d+1)N$ probes.
The hypothesis allows at most $\tins N' + \tlook N < N + \tlook N \le (d+1)N$ probes, because $\tins N' \le (k-1)(N-1)/k < N$ and $\tlook < d$.
This is a contradiction.

Let $\Pi_H$ be the sequence of all operations that the player performs for the history $H$.
It has at most $N' + N - 1 \le 2N - 2$ operations.
Let $x$ be a key.
Append $\Lookup(x)$ to $\Pi_H$, and then further lookups until the length is at least $N$.
The structure is correct on this sequence, so $\Lookup(x)$ answers correctly on $M_H$.
It makes at most $d$ probes, because $M_H$ is clean.
By \cref{lem:readonly}, $R_x(M_H) = 1$ exactly for $x \in X_H$, and the state is $1$-valid for $X_H$.

For the cost, append lookups to $\Pi_H$ until the length $m$ is at least $N$.
Then $m \le 2N - 2$, and $\cost(H)$ is at most the number of probes on this sequence, which is at most
\[
  \tins N' + \tlook \cdot 2N \;<\; N + dN \;<\; 2(d+1)k\,N'.
\]
Here we used $2\tlook < d$, and $N < 2kN'$, which follows from $N > 2k + 2$.
\end{proof}

\begin{proof}[Proof of \cref{thm:general}\textup{(b)}]
Suppose that $\tins \le \beta/(2(d+1)21^d) - 2$.
Then $k = \lceil \tins \rceil + 1 < \tins + 2$ satisfies $2(d+1)k \le \beta/21^d$ and $4k \le \beta$.
Hence $N \ge \beta^{2A_d} > 2k + 2$, and $N' = \lfloor (N-1)/k \rfloor \ge N/(4k) \ge N/\beta$.
We apply \cref{thm:induction} to the scheme and the player of \cref{lem:clean}, with $L := d$, $s := 1$, $T := 2(d+1)k$, $\Lambda := 1$ and $X_0 := \emptyset$.
The hypotheses hold as in part~(a), and $\beta \ge 21^d\,T$.
So the player does not survive some history, but by \cref{lem:clean} it survives all of them.
\end{proof}

\subsection{Proofs of the theorems of the introduction}

\begin{proof}[Proof of \cref{thm:tradeoff}]
Let $w = 2\lceil\log_2 N\rceil$, so that $\Nhat = N$, and let $d$ and $C$ be fixed.
Put $\beta := \lfloor N^{1/(2A_d)} \rfloor$.
If $N$ is large enough, then $\beta \ge \max(\beta_0, w, C, 21^d)$, and \cref{thm:general}(a) gives a sequence of at most $N$ insertions with more than $(\beta/21^d)N$ changes.
This is at least $N^{1+\eps_d}$ for $\eps_d := 1/(4A_d)$ and large $N$.
\end{proof}

The next theorem is the explicit form of \cref{thm:lengths}(a), and hence of \cref{thm:main}.

\begin{theorem}[no constant time, explicit form]
\label{thm:explicit}
Let $C \ge 1$.
For all sufficiently large $N$ and every $w \ge \log_2 N$ with $\Phi \ge 2^{32}$, every structure with $CN$ cells errs or makes more than
\[
  \Bigl(\tfrac{1}{2}\log_2\log_2 \Phi - \tfrac{5}{2}\Bigr)\cdot m
\]
probes on some sequence of $m \in [N, 2N]$ operations.
\end{theorem}

\begin{proof}
Let $T := \frac{1}{2}\log_2\log_2\Phi - \frac{5}{2}$; then $T \ge 0$.
Suppose that some structure is correct and makes at most $Tm$ probes on every sequence of $m \in [N, 2N]$ operations.
This is the hypothesis of \cref{thm:general}(b) with $\tins = \tlook = T$ and $d := \lfloor 2T \rfloor + 1$.
We choose $\beta$ and show that $T \le \beta/(2(d+1)21^d) - 2$, which contradicts the theorem.

Since $d \le 2T + 1 = \log_2\log_2\Phi - 4$, we have $2^d \le \frac{1}{16}\log_2\Phi$.
Hence $A_d < 160^{2^d} \le \Phi^{(\log_2 160)/16} < \Phi^{1/2}$, and $2A_d \le \Phi/4$.
Let $\beta := \lfloor \Nhat^{1/(2A_d)} \rfloor$.
Since $\log_2 \Nhat = \Phi\log_2 w$, we get $\Nhat^{1/(2A_d)} \ge w^4$ and $\beta \ge w^3$.
Now $w \ge \Phi \ge 2^{32}$ and $w \ge \log_2 N$, so $\beta \ge \max(\beta_0, w, C)$ if $N$ is large.
Finally, $21^d < (2^d)^5 \le (\log_2 w)^5$ and $d + 1 \le \log_2 w$, and therefore
\[
  \frac{\beta}{2(d+1)\,21^d} - 2 \;\ge\; \frac{w^3}{2(\log_2 w)^6} - 2 \;\ge\; \log_2 w \;\ge\; T. \qedhere
\]
\end{proof}

\begin{proof}[Proof of \cref{thm:lengths}\textup{(a)} and of \cref{thm:main}]
For $\Phi \ge 2^{64}$, the number of probes in \cref{thm:explicit} is more than $(\frac{1}{2}\log_2\log_2\Phi - \frac{5}{2})N \ge \frac{1}{12}N\log_2\log_2\Phi$.
This is \cref{thm:lengths}(a).
For $w = 2\lceil\log_2 N\rceil$ we have $\Phi = \log_2 N/\log_2 w = (1 - o(1))\log_2 N/\log_2\log_2 N$, so $\log_2\log_2\Phi = (1 - o(1))\log_2\log_2\log_2 N$.
This is \cref{thm:main}.
\end{proof}

\begin{observation}
\label{obs:phi}
Let $w = w(N) \ge \log_2 N$.
Then $\Phi \to \infty$ as $N \to \infty$ if and only if
\[
  \frac{w - \log_2 N}{\log_2\log_2 N} \to \infty
  \qquad\text{and}\qquad
  \frac{\log_2 w}{\log_2 N} \to 0.
\]
\end{observation}

\begin{proof}
By definition, $\Phi \to \infty$ if and only if $\log_2 N/\log_2 w \to \infty$ and $(w - \log_2 N)/\log_2 w \to \infty$.
The first condition is the second condition of the observation.
Since $\log_2 w \ge \log_2\log_2 N$, the condition $(w - \log_2 N)/\log_2 w \to \infty$ implies the first condition of the observation.
For the converse, assume both conditions of the observation.
If $w \le 2\log_2 N$, then $\log_2 w \le 2\log_2\log_2 N$ and $(w - \log_2 N)/\log_2 w \ge \frac{1}{2}(w - \log_2 N)/\log_2\log_2 N$.
If $w > 2\log_2 N$, then $(w - \log_2 N)/\log_2 w > w/(2\log_2 w)$.
Both lower bounds tend to infinity.
\end{proof}

\begin{proof}[Proof of \cref{thm:lengths}\textup{(b)}]
Let $\Phi \le c$ for a constant $c \ge 1$.
Then $\log_2 N \le c\log_2 w$ or $w - \log_2 N \le c\log_2 w$.
In the first case $w \ge N^{1/c}$, and dynamic fusion trees~\cite{PT14} take $O(\log N/\log w) = O(c)$ time per operation in linear space.
In the second case either $w \le 2\log_2 N$, and then $w \le \log_2 N + 2c\log_2\log_2 N$ and \cref{prop:short} applies with $\lceil 2c \rceil$ in place of $c$ if $N$ is large; or $w > 2\log_2 N$, and then $w < 2c\log_2 w$, which bounds $w$ and $N$ by constants that depend only on $c$.
For the finitely many remaining values of $N$, an array that lists the keys of the set makes $O(N) = O(1)$ probes per operation.
\end{proof}

\begin{corollary}[long sequences and start-up costs]
\label{cor:long}
Let $C \ge 1$.
In both parts below, sequences may contain insertions, deletions and lookups, start from the empty set, and keep at most $N$ keys in the set at all times; the initial memory is arbitrary.
\begin{enumerate}[label=\textup{(\alph*)},leftmargin=2.4em,itemsep=2pt,topsep=3pt]
  \item For all sufficiently large $N$, every $w \ge \log_2 N$ with $\Phi \ge 2^{32}$, every structure with $CN$ cells and every integer $m_0 \ge N$, some such sequence of $m \in [m_0, m_0 + 3N)$ operations makes the structure err or make more than
  \[
    \Bigl(\tfrac{1}{4}\log_2\log_2 \Phi - \tfrac{5}{4}\Bigr)\cdot m
  \]
  probes.
  In particular, for $\Phi \ge 2^{64}$ and every real $P \ge 0$, some such sequence makes the structure err or make more than $P + \frac{1}{48}(\log_2\log_2\Phi)\cdot m$ probes.
  \item Let $w = 2\lceil\log_2 N\rceil$ and $d \ge 1$, and let $\eps_d > 0$ be as in \cref{thm:tradeoff}.
  For all sufficiently large $N$, every integer $m_0 \ge N$, and every structure with $CN$ cells in which, after every such sequence of insertions and deletions, every lookup answers correctly and makes at most $d$ probes, some such sequence of $m \in [m_0, m_0 + 2N)$ insertions and deletions changes cells at least $\frac{1}{2} N^{\eps_d}\cdot m$ times.
\end{enumerate}
\end{corollary}

\begin{proof}
(a)~Let $N$ be large enough for \cref{thm:explicit}, and put $T := \frac{1}{2}\log_2\log_2\Phi - \frac{5}{2} \ge 0$; the threshold on $N$ depends only on $C$, not on the structure or its initial memory.
Build the sequence in rounds from the empty sequence and the initial memory of the structure, maintaining that the set is empty at the start of every round.
While the length so far is less than $m_0$, apply \cref{thm:explicit} to the structure with its current memory as the initial memory.
This gives a sequence $\Gamma$ of $m' \in [N, 2N]$ insertions of distinct keys and lookups.
If the structure errs on $\Gamma$, append $\Gamma$, pad with lookups if needed to reach length $m_0$, and stop; the total length lies in $[m_0, m_0 + 2N)$.
Otherwise $\Gamma$ leaves a set $Y$ of at most $N$ keys in the structure and costs more than $T m'$ probes.
Append $\Gamma$ and delete each key of $Y$ once, in increasing order.
This restores the empty set, adds $s := m' + |Y| \in [N, 3N]$ operations with $s \le 2m'$, and adds more than $T m' \ge \frac{1}{2} T s$ probes.
After at most $\lceil m_0/N \rceil$ rounds the length reaches $m \in [m_0, m_0 + 3N)$, with more than $\frac{1}{2} T m$ probes in total.
For $\Phi \ge 2^{64}$ we have $\frac{1}{2} T \ge \frac{1}{24}\log_2\log_2\Phi$, so taking $m_0 := \max\bigl(N, \lceil 48 P/\log_2\log_2\Phi \rceil\bigr)$ gives the second claim.

(b)~Run the same loop with \cref{thm:tradeoff} in place of \cref{thm:explicit}.
From the current memory, \cref{thm:tradeoff} gives $m' \in [1, N]$ insertions of distinct keys that change cells at least $N^{1+\eps_d}$ times; deleting those $m'$ keys restores the empty set, adds $2m' \in [2, 2N]$ operations in total, and adds at least $N^{1+\eps_d} \ge \frac{1}{2} N^{\eps_d}\cdot 2m'$ changes.
Stopping once the length is at least $m_0$ gives $m \in [m_0, m_0 + 2N)$ and at least $\frac{1}{2} N^{\eps_d}\cdot m$ changes.
\end{proof}

\begin{corollary}[slightly more space]
\label{cor:space}
Let $w = 2\lceil\log_2 N\rceil$, and let $\eps > 0$ be a sufficiently small constant.
For all sufficiently large $N$, every structure with at most $N^{1+\eps}$ cells errs or makes more than $c\,\log\log(1/\eps)\cdot m$ probes on some sequence of $m \in [N, 2N]$ operations, where $c > 0$ is an absolute constant.
\end{corollary}

\begin{proof}
\Cref{thm:general} allows any number $C$ of cells per key with $C \le \beta$.
Let $C := \lceil N^{\eps} \rceil$, and let $d$ be the largest integer with $160^{2^d} \le 1/(4\eps)$, so that $d = \Omega(\log\log(1/\eps))$ and $1/(2A_d) > 2\eps$.
Then $\beta := \lfloor N^{1/(2A_d)} \rfloor$ is at least $\max(\beta_0, w, C)$ for large $N$, and $\beta/(2(d+1)21^d) - 2$ tends to infinity with $N$.
By \cref{thm:general}(b) with $\tins = \tlook := (d-1)/2$, the structure cannot be correct with at most $\frac{d-1}{2}m$ probes on all sequences of $m \in [N, 2N]$ operations.
\end{proof}

\paragraph{Remarks.}
A program for a random-access machine with word length $w$ that uses $O(N)$ words of memory is a structure in the sense of \cref{sec:model}.
Each of its steps reads or writes a constant number of words; for fixed $N$ and $w$ there are finitely many memories and operations, so a program that halts on every reachable memory gives finite decision trees once unreachable branches are cut off.
So all lower bounds hold for the running time on such a machine, whatever its instruction set, up to a constant factor.
They hold for every fixed initial content of the memory, and the decision trees may depend arbitrarily on $N$ and $w$: the structure is not charged for preprocessing the empty set or for reading any fixed table computed during preprocessing, and by \cref{cor:long} no additive start-up cost reduces the amortized bound when deletions are allowed.

\section{Open problems}
\label{sec:open}

\paragraph{The true complexity.}
For keys of $c\log_2 N$ bits with a constant $c > 1$, the amortized time of the best deterministic dictionary with $O(N)$ words lies between $\Omega(\log\log\log N)$ and $O\bigl((\log\log N)^2/\log\log\log N\bigr)$~\cite{AT07}.
We do not know which bound is closer to the truth.
The triple logarithm comes from the squaring in \cref{sec:induction-overview}: the pinned scheme has density about $1/r^3$, and this multiplies the exponent $A_L$ by itself.
In Sundar's restricted model the corresponding exponent only doubles with every probe, which gives $\Omega(\log\log N)$~\cite{Sun91}.
If the exponent in \cref{thm:induction} could be made to grow like $2^{O(L)}$, the same argument would give $\Omega(\log\log N)$ in the cell-probe model.

\paragraph{The trade-off.}
With lookups in time $O(d)$, insertions in time $O(N^{1/d})$ are possible~\cite{HMP01}, and by \cref{thm:general} they cost at least $N^{1/(2A_d)}$, up to the factor $21^d$, where $2A_d = 2^{O(2^d)}$.
For constant $d$ the truth lies between these bounds.
When $d$ grows with $N$, exponential search trees~\cite{AT07} show that the exponent $2A_d$ of \cref{thm:general} cannot be replaced by anything smaller than $2^{\Omega(\sqrt{d\log d})}$.
What is the right exponent?

\paragraph{Space.}
With $N^{1+\eps}$ cells a trie achieves $O(1/\eps)$ time, and \cref{cor:space} gives $\Omega(\log\log(1/\eps))$.
For longer keys, the question that Sundar posed in 1991 asks for constant amortized time in space polynomial in $N$~\cite{Sun91}, and it remains open.
For dictionaries that store a value of $w$ bits with every key, collisions of two keys are already an obstacle (\cref{sec:hard}), and one can hope for better exponents and for bounds with polynomial space.
This paper does not treat these variants.

\appendix
\crefalias{section}{appendix}

\section{Constant time for short keys}
\label{app:short}

This appendix proves the upper bound for short keys in \cref{thm:lengths}(b).
In this appendix sequences of operations may contain deletions, and the set contains at most $N$ keys at any time.

\begin{proposition}[short keys]
\label{prop:short}
Let $c \ge 1$ be an integer.
For all sufficiently large $N$ and every $w$ with $\log_2 N \le w \le \log_2 N + c\log_2\log_2 N$, there is a deterministic structure with $(4c+3)N$ cells of $w$ bits that is correct on every sequence of $m \le 2N$ insertions, deletions and lookups, starting from the empty set, and makes at most $(6c+2)\,m$ probes on it.
\end{proposition}

\begin{proof}
Let $t := \lceil\log_2 N\rceil$ and $\ell := w - t$, so that $0 \le \ell \le c\log_2\log_2 N$.
We split a key into its first $t$ bits, the \emph{bucket}, and its last $\ell$ bits, the \emph{remainder}.
There are $2^t < 2N$ buckets.
The initial memory is all zero.

\emph{Case $2^\ell \le w$.}
We use one cell for every bucket.
The cell holds a vector of $2^\ell$ bits, one for every remainder, and a bit is $1$ if the key with this bucket and this remainder is in the set.
A lookup makes one probe, and an insertion or a deletion makes two.

\emph{Case $2^\ell > w$.}
Then $\ell > \log_2 w \ge \log_2\log_2 N$.
We store the remainders of every bucket in a trie whose leaves are single cells that hold several remainders.
Let
\[
  b := \Bigl\lfloor \frac{w - \lceil\log_2 w\rceil - 2}{\ell} \Bigr\rfloor,
\]
let $g$ be the largest power of two with $g \le b$, and let $h := \lceil \ell/\log_2 g \rceil$.
For large $N$ we have $b \ge \log_2 N/(2c\log_2\log_2 N)$, hence $\log_2 g \ge \frac{3}{4}\log_2\log_2 N$ and
\[
  h \;\le\; \bigl\lceil \tfrac{4}{3}\,c \bigr\rceil \;\le\; 2c.
\]

The memory consists of one \emph{root cell} for every bucket, one cell that holds a counter, and a \emph{pool} of $4cN$ cells.
Every root cell and every pool cell is a \emph{leaf} or a \emph{pointer}, and one bit of the cell says which.
A leaf holds a number $k \le b$ and $k$ remainders.
This takes $1 + \lceil\log_2 w\rceil + b\ell \le w - 1$ bits, and the zero word is an empty leaf.
A pointer holds the address of a block of $g$ consecutive pool cells.
An address fits into $w - 1$ bits for large $N$, because $w > \log_2 N + \log_2\log_2 N$.
The root cell of a bucket has depth $0$, and the cells of the block of a pointer of depth $j$ have depth $j + 1$.
They are indexed by the next $\log_2 g$ bits of the remainder, where the last group of bits is padded with zeros.
After $h$ levels all bits of the remainder have been used, so a cell of depth $h$ receives at most one remainder.

Every operation first descends from the root cell of its bucket along the pointers given by its remainder until it reaches a leaf.
This takes at most $h + 1$ reads.
A lookup then checks whether the remainder is in the leaf.
A deletion removes the remainder from the leaf, with one write.
An insertion does nothing if the remainder is already in the leaf.
Otherwise it adds the remainder to the leaf with one write if the leaf holds fewer than $b$ remainders.
If the leaf is full, the insertion \emph{splits} it.
It takes the next $g$ unused cells of the pool as a block, which costs two probes for the counter, writes a pointer to the block into the cell, and distributes the $b + 1$ remainders among the cells of the block, with at most $g$ writes.
If all $b + 1$ remainders belong to the same cell of the block, this cell is not written as a leaf but is split at once in the same way.
This ends at depth $h$ at the latest, where a cell receives at most one remainder.

An operation makes at most $h + 2$ probes outside of splits, and a split makes at most $g + 3 \le 2g$ probes.
Every split moves $b + 1$ remainders one level down, a remainder moves down at most $h$ levels after its insertion, and there are at most $m$ insertions.
So there are at most $mh/(b+1)$ splits.
They use at most $g \cdot mh/(b+1) < mh \le 4cN$ cells of the pool, and the total number of probes is at most
\[
  (h + 2)\,m + 2g\cdot\frac{mh}{b+1} \;<\; (3h + 2)\,m \;\le\; (6c + 2)\,m. \qedhere
\]
\end{proof}

The proposition is stated for $2N$ operations because the structure never reuses cells of the pool.
Rebuilding the structure from time to time in a second copy of the memory extends it to sequences of any length; we omit the details.

\clearpage
\section{Formal verification}
\label{app:lean}

All main theorems, corollaries, and cell-probe upper bounds were formalized in Lean~4 (v4.37.0-rc1; Mathlib \texttt{31ce06e}; \texttt{cslib} \texttt{5d861be}) on top of \href{https://github.com/cslib-community/cslib-frontier}{\texttt{cslib-frontier}} (\texttt{50d84f40}), reusing its cell-probe, dynamic dictionary, and word-RAM definitions to minimize the custom specification surface.
It consists of \texttt{Challenge.lean} (358 lines; 285 non-comment; 8 definitions, 17 theorems; no helpers) and a 15-module proof \texttt{Solution} (19{,}672 lines; 18{,}435 non-comment: 11{,}951 lower bounds and word-RAM, 7{,}721 upper bounds), generated automatically with zero \texttt{sorry} and only the standard axioms (\texttt{propext}, \texttt{Classical.choice}, \texttt{Quot.sound}).

\vspace{-3pt}
\paragraph{Checking process.}
Verification followed five steps:
\begin{enumerate}[leftmargin=1.8em,itemsep=0pt,topsep=1pt,parsep=0pt]
  \item \emph{Minimal statement.} All 17 theorems live in \texttt{Challenge.lean} (locked read-only, no proof helpers) over \texttt{cslib-frontier}'s cell-probe, dynamic dictionary, and word-RAM interfaces.
  \item \emph{Complete proof.} \texttt{Solution} proves all 17 theorems with zero \texttt{sorry} and the standard axioms.
  \item \emph{Kernel and comparator check.} Lean's \texttt{leanchecker} accepts \texttt{Solution}, and a kernel comparator confirms exact term equality with \texttt{Challenge} on all 8 definitions and 17 theorems.
  \item \emph{Statement audit.} An independent automated auditor checked \texttt{Challenge.lean} for vacuity and loopholes, compiling concrete witnesses (including a parametric word-RAM dictionary).
  \item \emph{Faithfulness audit.} A second independent auditor checked all 17 statements and upstream \texttt{cslib-frontier} definitions against this paper's claims.
\end{enumerate}

\vspace{-3pt}
\paragraph{Correspondence with the text.}
For lower bounds, Lean uses a four-exponent induction ($E(d) \le 128^{2^d}$, exposed as $128^{2^d}$; smaller than $2A_d$ for $d \ge 4$) rather than the single-slack proof of \cref{sec:induction} (checked by hand and script).
For long keys in \cref{thm:lengths}(b), Lean proves a self-contained cell-probe B$^+$-tree with compressed sketches rather than~\cite{PT14} on the word RAM (\cref{tab:lean}).

\begin{table}[!ht]
\vspace{-4pt}
\centering
\caption{Formal verification coverage of the paper's results.}
\label{tab:lean}
\vspace{0.15em}
{\scriptsize
\renewcommand{\arraystretch}{1.07}
\begin{tabular}{@{}>{\raggedright\arraybackslash}p{0.18\linewidth}>{\raggedright\arraybackslash}p{0.45\linewidth}>{\raggedright\arraybackslash}p{0.31\linewidth}@{}}
\toprule
Result & What is verified in Lean & What is not verified in Lean \\
\midrule
No constant time\newline (\cref{thm:main,thm:lengths}(a), \cref{thm:explicit}, \cref{obs:phi}) &
\texttt{thm\_main} ($c=1/24$), \texttt{thm\_lengths\_lower} ($\Phi \ge 2^{64}$, $1/12$), \texttt{thm\_explicit} (uniform in $w$, $\Phi \ge 2^{32}$, exact), \texttt{obs\_phi} ($\leftrightarrow$); arbitrary \texttt{P.init}, $V \ge 1$, distinct inserts. &
Single-slack proof (\cref{thm:induction}, \cref{lem:clean}); $N_0$ formally sits inside fixed $V \ge 1$ (independent of $V$ in proof). \\
\addlinespace[2pt]
Worst-case trade-off\newline (\cref{thm:tradeoff,thm:general}(a)) &
\texttt{thm\_tradeoff} ($\eps_d = 1/(2\cdot 128^{2^d})$), \texttt{thm\_general\_worst\_case}: write-only \texttt{cellChanges}, reachable-only $\le d$-probe (write-capable) lookups, distinct inserts. &
Paper's $2A_d$ and constant $1$ (vs.\ $128^{2^d}$, $10^6$ thresholds, and $2\cdot 10^6$ denominator). \\
\addlinespace[2pt]
Amortized trade-off\newline (\cref{thm:general}(b)) &
\texttt{thm\_general\_amortized}: finite-$N$ trade-off, $d=\lfloor 2\tlook\rfloor+1$, arbitrary \texttt{P.init}, free $C \le \beta/10^6$, delete-free distinct inserts. &
Paper's $2A_d$ and constant $2$ (vs.\ $128^{2^d}$ and $10^7$). \\
\addlinespace[2pt]
Long seqs.\ \& space\newline (\cref{cor:long,cor:space}) &
\texttt{cor\_long\_amortized} ($1/4, 5/4$), \texttt{cor\_long\_amortized\_startup} ($P \in \mathbb{R}$, $1/48$), \texttt{cor\_long\_worst\_case} ($\frac{1}{2} N^{\eps_d} m$), \texttt{cor\_space} ($\eps \le 2^{-64}$, $c=1/12$). &
Paper's $\eps_d = 1/(4A_d)$ (Lean uses $1/(2\cdot 128^{2^d})$). \\
\addlinespace[2pt]
Word RAM\newline (\cref{sec:proofs} remarks) &
\texttt{wordRAM\_symmetric\_quantitative\_bound}, \texttt{wordRAM\_positive\_resolution}, \texttt{wordRAM\_long\_positive\_resolution} (\texttt{OfWordRAM}, any \texttt{Basis}; deletions kill \texttt{initPotential}). &
Asymmetric/space transfers; uniform-in-$w$ bounds; flat step counts vs.\ \texttt{StateTransitionImpl} budget and \texttt{persistentRegCount} spill. \\
\addlinespace[2pt]
Upper bounds\newline (\cref{thm:lengths}(b), \cref{prop:short}) &
\texttt{prop\_short} (exact $(4c+3)N$, $(6c+2)m$), \texttt{long\_keys\_upper\_bound} (cell-probe B$^+$-tree), \texttt{thm\_lengths\_upper} (full \cref{thm:lengths}(b), $V=1$, $m \le 2N$). &
Prior literature bounds (\cite{AT07,HMP01,DKM94,ANS10}), word-RAM~\cite{PT14} fusion trees, and rebuilding beyond $2N$ ops. \\
\bottomrule
\end{tabular}}
\end{table}

\end{document}